\documentclass[acmsmall,screen,nonacm]{acmart}
\IfFileExists{libertine.sty}{}{\usepackage{lmodern,amssymb}}
\acmJournal{TOCL}
\setcopyright{none}
\acmDOI{}
\usepackage{mathtools,booktabs}
\IfFileExists{stmaryrd.sty}{\usepackage{stmaryrd}}{%
  }

\theoremstyle{acmplain}
\newtheorem{theorem}{Theorem}[section]
\newtheorem{lemma}[theorem]{Lemma}
\newtheorem{remark}[theorem]{Remark}

\theoremstyle{acmdefinition}
\newtheorem{definition}[theorem]{Definition}
\newtheorem{example}[theorem]{Example}
\newcommand{\N}{\mathbb N}
\newcommand{\Z}{\mathbb Z}
\newcommand{\Q}{\mathbb Q}
\newcommand{\R}{\mathbb R}
\newcommand{\St}{\mathcal S}
\newcommand{\W}{\mathcal W}
\newcommand{\ar}{\models_{\rm ar}}
\newcommand{\inv}{\mathsf{PRHL}_{\rm inv}}
\newcommand{\aw}{\mathsf{AWP}}
\newcommand{\tr}[4]{\{#1\}\,#2\sim #3\,\{#4\}}
\newcommand{\goal}{\tr{\varphi}{C}{D}{\psi}}
\newcommand{\wh}[2]{\mathsf{while}\ #1\ \mathsf{do}\ #2}
\newcommand{\ite}{\mathsf{if}\ B\ \mathsf{then}\ C\ \mathsf{else}\ D}
\newcommand{\fin}{\mathsf{FinSet}}

\newcommand{\test}{\mathcal L}
\newcommand{\ruleid}[1]{\quad\text{\normalfont\small\textsc{#1}}}
\newcommand{\sem}[1]{\mathopen{[\![}#1\mathclose{]\!]}}
\newcommand{\Dist}{\mathcal D}
\newcommand{\supp}{\operatorname{sp}}
\newcommand{\cp}{\operatorname{cp}}
\newcommand{\PV}{\mathrm{PV}}
\newcommand{\pair}[2]{\langle #1,#2\rangle}
\newcommand{\zz}{\bar z}
\newcommand{\xx}{\bar x}
\newcommand{\ssv}{\bar s}
\newcommand{\ttv}{\bar t}
\newcommand{\nv}{\mathsf n}

\newcommand{\turn}{\inv\vdash}
\begin{document}

\title[Relative Completeness of PRHL]{Relative Completeness of Probabilistic Relational Hoare Logic}
\author{Xin Sun}
\authornote{Corresponding author.}
\email{xin.sun.logic@gmail.com}
\affiliation{%
  \department{School of Mathematics and Statistics}
  \institution{Taishan University}
  \city{Taian}
  \country{China}}
\affiliation{%
  \department{Institute of Philosophy}
  \institution{John Paul II Catholic University of Lublin}
  \city{Lublin}
  \country{Poland}}

\author{Piotr Kulicki}
\email{piotr.w.kulicki@gmail.com}
\affiliation{%
  \department{Faculty of Administration and Social Sciences}
  \institution{Warsaw University of Technology}
  \city{Warsaw}
  \country{Poland}}

\author{Shan Jiang}
\email{jiangshan0826@126.com}
\affiliation{%
  \department{School of Mathematics and Statistics}
  \institution{Taishan University}
  \city{Taian}
  \country{China}}

\authorsaddresses{Authors' Contact Information:
Xin Sun, \href{mailto:xin.sun.logic@gmail.com}{xin.sun.logic@gmail.com},
School of Mathematics and Statistics, Taishan University, Taian, China,
and Institute of Philosophy, John Paul II Catholic University of Lublin, Lublin, Poland;
Piotr Kulicki, \href{mailto:piotr.w.kulicki@gmail.com}{piotr.w.kulicki@gmail.com},
Faculty of Administration and Social Sciences, Warsaw University of Technology, Warsaw, Poland;
Shan Jiang, \href{mailto:jiangshan0826@126.com}{jiangshan0826@126.com},
School of Mathematics and Statistics, Taishan University, Taian, China.}

\renewcommand{\shortauthors}{Sun, Kulicki, and Jiang}

\begin{abstract}

 The relative completeness problem for probabilistic relational Hoare
logic (PRHL) has remained open  since the logic was introduced
in 2009. We resolve this problem for probabilistic while-programs over
integer states under ordinary coupling semantics. Our proof system
covers arbitrary pairs of programs, with no requirement of structural
similarity or almost-sure termination.
We characterize the existence of a coupling supported on the
postcondition by   a family
of expectation inequalities.
Computing weakest preexpectations separately for the two programs
yields a relational weakest precondition expressible in first-order
arithmetic. For loops, we supplement the invariant equation with
residual bounds that guarantee that the invariant denotes the exact
weakest preexpectation. The resulting proof system admits finite
derivations and is sound and complete relative to validity in
standard first-order integer arithmetic.

\end{abstract}


\maketitle

\section{Introduction}

Hoare logic relates the state in which a program starts to the states
in which it can terminate. A precondition specifies the admissible
initial states, and a postcondition describes what must hold upon
termination. The logic provides rules for deriving such specifications
from the structure of a program. Over the past several decades, Hoare logic has become a fundamental tool in formal program verification.
It has been successfully applied to   recursive programs
\cite{FoleyH71,AptBO09,SunLi26}, probabilistic programs
\cite{Hartog02,RandZdancewic2015,SunSBLC25} and quantum programs
\cite{Ying11,Unruh19,DengF22,Sun26QHL}.

Probabilistic relational Hoare logic (PRHL) extends this approach to
pairs of probabilistic programs. Originally introduced in 2009 to verify
cryptographic constructions~\cite{BartheGregoireBeguelin2009}, PRHL
has since been used to reason about differential
privacy~\cite{BartheEtAl2013} and probabilistic
couplings~\cite{BartheEtAl2015,BartheHsu2020}.
A PRHL judgment $\goal$ relates two commands $C$ and $D$.
For every pair of initial states $(s,t)$ satisfying $\varphi$, the
output subdistributions of $C$ from $s$ and $D$ from $t$ must admit
a coupling whose support consists entirely of pairs satisfying $\psi$.
Thus $\psi$ defines a relation on states, and its lifting relates
the two output subdistributions.

A central question in the study of Hoare logic is whether
its proof system is relatively complete. Given an assertion
language and its intended interpretation, a proof system
is said to be \emph{relatively complete} if every
semantically valid Hoare judgment admits a finite derivation
in which all valid formulas of the assertion language
may be used as axioms. In the setting of PRHL, the
corresponding question is whether every semantically
valid relational judgment $\goal$, where $\varphi$ and
$\psi$ are Boolean assertions over pairs of program
states, can be derived relative to the underlying
assertion theory. The relative completeness of PRHL
has remained an open problem since its introduction
in 2009~\cite{BartheGregoireBeguelin2009,
SunZhaoMingalieva2026}.

Two recent results provide partial answers to this
question. Avanzini et al.~\cite{AvanziniEtAl2025}
introduced eRHL, a quantitative probabilistic relational
Hoare logic in which assertions are nonnegative
extended-real-valued functions on pairs of program states.
They proved that, for almost surely terminating programs
$C$ and $D$, a PRHL judgment $\goal$ is semantically
valid if and only if the corresponding eRHL judgment 
is derivable in eRHL
\cite[Theorem~5.3]{AvanziniEtAl2025}.
This characterization allows the two programs to
differ in their syntactic structure, but requires
both programs to terminate almost surely.
Following a different approach, Sun, Zhao, and
Mingalieva~\cite{SunZhaoMingalieva2026} investigated
weakest preconditions for fragments of PRHL.
They developed four proof systems and established
their relative completeness for the corresponding
fragments. These results are restricted to pairs of
structurally similar programs.

\paragraph{Main result.}
To the best of our knowledge, this is the first relative completeness
result for Boolean PRHL judgments under ordinary coupling semantics
that requires neither almost-sure termination nor structural similarity
for the probabilistic while-language of Section~\ref{sec:sem}.
We retain ordinary
coupling semantics and give a new calculus $\inv$ with auxiliary
judgments about expectations.
More precisely, for arbitrary programs
$C,D$ and for all
relational assertions $\varphi,\psi$, we establish
\[
    \models\goal
    \quad\Longleftrightarrow\quad
    \turn\goal.
\]
The only oracle required by $\inv$ is validity in
standard first-order integer arithmetic.

\paragraph{Overview of the approach.}
The central idea of our approach is to reduce relational
reasoning about two probabilistic programs to independent
reasoning about each of them. Using Strassen's theorem
\cite{Strassen1965}, we characterize the validity of a
PRHL judgment by a family of expectation inequalities,
each comparing expectations associated with the two
programs. This allows us to analyze the programs
independently, regardless of their syntactic structures.

We then apply the weakest-preexpectation calculus to
transform these inequalities into conditions on initial
states. By establishing a uniform arithmetic representation
of weakest preexpectations, we express the entire family
of inequalities as a single first-order arithmetic formula,
which serves as the relational weakest precondition.

Finally, we develop a sound and relatively complete
unary calculus for weakest preexpectations. The key
challenge is to characterize exact loop invariants
in the presence of possible nontermination.
Combining this unary calculus with our characterization
of PRHL judgments yields a sound and relatively
complete relational proof system.

Section~\ref{sec:sem} gives the semantics of programs and PRHL judgments.
Section~\ref{sec:tests} encodes finite sets of states and uses their
codes to characterize couplings by expectation tests.
Section~\ref{sec:unary} uses bounded execution lists to represent
weakest preexpectations in arithmetic and develops the unary calculus.
Section~\ref{sec:boolean} proves the relational results.
Sections~\ref{sec:discussion} and~\ref{sec:conclusion} discuss related
work and open questions.

\section{Probabilistic programs and relational Hoare logic}
\label{sec:sem}

We define the programming language and its subdistribution semantics,
then use relational lifting to define validity in PRHL. Our notation
largely follows Sun, Zhao, and Mingalieva~\cite{SunZhaoMingalieva2026}.

\subsection{States, expressions, and assertions}\label{sec:assert}

Let $\PV$ be a finite set of program variables, written $X,Y,Z,\ldots$,
and let $\mathrm{LV}$ be a disjoint countably infinite set of logical
variables, written $x,y,z,\ldots$. We write $\mathbb B=\{\top,\bot\}$
for the set of Boolean values.
A state $s:\PV\to\Z$ assigns an integer to each program variable.
Write $\St$ for the set of states. Arithmetic expressions $E$ are
built from integer constants and program variables using $+,-,\times$.
Boolean expressions $B$ use Boolean values, comparisons
$<,\le,=,\ge,>$ of arithmetic expressions, negation, and conjunction.
We use the standard interpretations $\sem E:\St\to\Z$ and
$\sem B:\St\to\mathbb B$.
For a Boolean expression $B$, its indicator $[B]$ satisfies
$[B](s)=1$ if $\sem B s=\top$ and $[B](s)=0$ otherwise.
Fix an ordering $\bar X=(X_1,\ldots,X_k)$ of $\PV$ and write
$s(\bar X)=(s(X_1),\ldots,s(X_k))$. For $j\in\{1,2\}$, let
$\bar X^j=(X_1^j,\ldots,X_k^j)$. Let $\xx=(x_1,\ldots,x_r)$ be a possibly empty tuple of distinct
logical variables. We write $(\xx,y)$ for its extension by $y$.
A valuation $\eta$ assigns integers to logical variables, with
$\eta(\xx)=(\eta(x_1),\ldots,\eta(x_r))$.

\begin{definition}[Relational assertions and their arithmetic interpretation]\label{relassert}
A relational assertion is a first-order formula over $(\Z,0,1,+,-,\cdot,<)$
with   logical variables  and tagged program variables.  Explicitly, with $x \in \mathrm{LV} $, relational expressions and assertions are defined by
\begin{align*}
 e &::=n\mid X^1\mid X^2\mid x\mid e+e\mid e-e\mid e\cdot e,\\
 \varphi &::=\top\mid e=e\mid e<e\mid\neg\varphi
     \mid(\varphi\land\varphi)\mid\exists x\,\varphi .
\end{align*}

\end{definition}

We use the usual logical abbreviations. 
At $(s,t)$, interpret $X^1$ by $s(X)$, $X^2$ by $t(X)$ and $x$ by
$\eta(x)$. In particular, $(s,t)\models_\eta\exists x\,\varphi$ holds if and only if
$(s,t)\models_{\eta[x\mapsto m]}\varphi$ for some $m\in\Z$.
The relation defined by an assertion is
$\sem\varphi_\eta=\{(s,t)\in\St^2:(s,t)\models_\eta\varphi\}$. 

For any relational assertion $\varphi$, 
let $\bar x=(x_1,\ldots,x_k)$ and
$\bar y=(y_1,\ldots,y_k)$ be two disjoint tuples
of fresh logical variables.
Its
\emph{arithmetic translation}, denoted by
$ \varphi^{\mathrm{ar}}_{\bar x,\bar y} $,
is the arithmetic formula obtained from $\varphi$
by simultaneously replacing every occurrence
of $X_i^1$ by $x_i$ and every occurrence of
$X_i^2$ by $y_i$, for $1\leq i\leq k$,
avoiding variable capture. 
For example, let $\PV=\{X,Y\}$ with the ordering
$\bar X=(X,Y)$, and consider the relational assertion
$\varphi\equiv X^1+z=Y^2\land X^2\geq0$.
For any pair of states $s,t\in\St$ and valuation
$\eta$, we have $(s,t)\models_\eta\varphi$ if and
only if $s(X)+\eta(z)=t(Y)$ and $t(X)\geq0$.
Let $\bar x=(x_1,x_2)$ and $\bar y=(y_1,y_2)$. Its arithmetic
translation is
$ \varphi^{\mathrm{ar}}_{\bar x,\bar y} \equiv
x_1+z=y_2\land y_1\geq0$.

\subsection{Programs and weakest preexpectations}

For a countable set $A$,
$
 \Dist(A)=\{\mu:A\to[0,1]\mid \|\mu\|:=\textstyle\sum_{a\in A}\mu(a)\le1\}
$ is  the set of probability subdistributions on $A$. 
The support is $\supp(\mu)=\{a:\mu(a)>0\}$ and the mass of $U\subseteq A$
is $\mu(U)=\sum_{a\in U}\mu(a)$. A probability distribution has mass one.
The Dirac distribution $\delta_a$ assigns unit mass to $a$.
An \emph{expectation} on $A$ is a bounded function $f:A\to\R$.
Constants denote constant functions, and all operations and comparisons on subdistributions and expectations 
are pointwise.

Let
  $\zz =(z_1,\ldots,z_r)$ be a tuple of logical variables.
A parameterized real-valued function on $A$ is a function
$
    f:A\times\Z^r\longrightarrow\R.
$
For each $a\in A$ and each valuation $\eta$, we write $f(a,\eta)$ as an
abbreviation for $f(a,\eta(\zz))$. 
We say that $f$ is \emph{uniformly bounded} if there
exists a real number $M\geq 0$ such that
$
    |f(a,\eta)|\leq M
    \ \text{for every }a\in A
    \text{ and every valuation }\eta.
$
Holding parameters fixed, define
$\pair{\mu}{f}=\sum_{a\in A}\mu(a)f(a)$. In particular,
$\pair{\mu}{1}=\|\mu\|$ and $\pair{\mu}{[\,\cdot\in U\,]}=\mu(U)$.
 The sum converges absolutely since
$\sum_a\mu(a)|f(a)|\le\|\mu\|\sup_a|f(a)|$.
A nonnegative sum over a countable set is the supremum of its finite
subsums. Thus its terms may be grouped in either order. The same holds
for absolutely summable signed terms by splitting off their positive and
negative parts.

We write $0\leq f_n\uparrow f$ if, for every $a\in A$,
$
    0\leq f_n(a)\leq f_{n+1}(a)
    \ \text{for all }n\in\N,
    \
    \lim_{n\to\infty}f_n(a)=f(a).
$
We use the monotone convergence theorem in its discrete form. If
$0\le f_n\uparrow f$, then
$\sum_a\mu(a)f_n(a)\uparrow\sum_a\mu(a)f(a)$.
For any subset $U\subseteq A$, let $\mathbf{1}_U$
denote its indicator function, defined by
$\mathbf{1}_U(a)=[a\in U]$ for every $a\in A$.
For a sequence $(U_n)_{n\in\N}$ of subsets of $A$,
we write $U_n\uparrow U$ if $U_n\subseteq U_{n+1}$
for every $n\in\N$ and $U=\bigcup_{n\in\N}U_n$.
In this case, $\mathbf{1}_{U_n}\uparrow\mathbf{1}_U$,
and the monotone convergence theorem yields
$\mu(U_n)\uparrow\mu(U)$.
This property is known as \emph{continuity from below}.

\begin{definition}[Commands and their semantics]\label{commands}
Let $r=\{a_i:k_i\}_{i=1}^m$, where $m\ge1$, the $k_i$ are distinct
integers, and the $a_i$ are positive rationals summing to one.
Commands $C,D$ are finite syntax trees generated by
\[
 C::=\mathsf{skip}\mid X\leftarrow E\mid X\xleftarrow{\$}r
 \mid C;D\mid\ite\mid\wh B C .
\]
Write $\sem C s$ for the output subdistribution at $s$ and
$(\sem C s)(u)$ for its mass at $u$. Extend the semantics
linearly to an input subdistribution $\mu$ by
$
  \sem C(\mu)(u)=\sum_{s\in\St}\mu(s)(\sem C s)(u).
$
For the atomic commands set
\begin{align*}
 \sem{\mathsf{skip}}s&=\delta_s,\qquad
 \sem{X\leftarrow E}s=\delta_{s[X\mapsto \sem E s]},\qquad
 \sem{X\xleftarrow{\$}r}s=\sum_{i=1}^m a_i\delta_{s[X\mapsto k_i]} .
\end{align*}
For sequential composition and branching put
\begin{align*}
 \sem{C;D}s&=\sem D(\sem C s),\qquad
 \sem{\ite}s=[B](s)\sem C s+[\neg B](s)\sem D s .
\end{align*}
For $W=\wh B C$ write $(\mu|_B)(s)=[B](s)\mu(s)$ for restriction.
Starting at $\rho_0=\delta_s$, set
$\rho_{j+1}=\sem C(\rho_j|_B)$ and
$\sem W s=\sum_{j\ge0}\rho_j|_{\neg B}$.
 
\end{definition}

In a sequential composition, each terminating output of $C$ supplies an input to $D$.
Thus $(\sem{C;D}s)(v)=\sum_{u\in\St}(\sem C s)(u)(\sem D u)(v)$.
At the loop head, restriction splits $\rho_j$ into
$\rho_j|_B$ and $\rho_j|_{\neg B}$ without rescaling either part.
The former continues through the body, and the latter records exits
after exactly $j$ completed iterations.

\begin{example}
For a running example, let $A:=X\xleftarrow{\$}\{\tfrac12:0,\tfrac12:1\}$
and consider the loop $W:=\wh{X=1}{A}$ on a single integer variable.
Write $s_i$ for the state with $X=i$. Starting at $s_1$, the initial exit
mass is zero. After the first body execution
$\rho_1=(\delta_{s_0}+\delta_{s_1})/2$. For $j\ge1$,
$\rho_j=2^{-j}(\delta_{s_0}+\delta_{s_1})$ and
$\rho_j|_{X\ne1}=2^{-j}\delta_{s_0}$.
Indeed, only the mass $2^{-j}$ at $s_1$ continues, and $A$ divides it
equally between the two states. Since $\sum_{j=1}^n2^{-j}=1-2^{-n}$,
the output distribution is $\delta_{s_0}$.  

\end{example}

\begin{definition}[Weakest preexpectations {\cite{McIverMorgan2005}}]
For a bounded expectation $f$ with logical parameters $\zz$ and valuation $\eta$, put
$
 \W_C(f)(s,\eta)=\pair{\sem C s}{f(\cdot,\eta)}
             =\sum_u (\sem C s)(u)f(u,\eta).
$

\end{definition}

When the context fixes    $\eta$,
we omit   it from   expectations.
We use the standard duality between forward subdistributions and backward
expectations \cite{McIverMorgan2005} in the following discrete form.
\begin{lemma}[Duality]\label{duality} 
The map $\W_C$ is linear, preserves nonnegativity and is monotone.
For each bounded   $f$,
$
 \pair{\sem C(\mu)}{f}=\pair{\mu}{\W_C(f)}.
$
\end{lemma}

For a loop $ \wh B C$, define $T_{B,C}(f)=[B]\W_C(f)$,
$T_{B,C}^0(f)=f$ and $T_{B,C}^{n+1}(f)=T_{B,C}(T_{B,C}^n(f))$.
The following composition and loop identities are standard in weakest
preexpectation semantics \cite{McIverMorgan2005,BatzEtAl2021}.

\begin{lemma}[Exit series]\label{exit}
For bounded   $f$,
\begin{equation}\label{series}
 \W_{C;D}(f)=\W_C(\W_D(f)),\qquad
 \W_W(f)=\sum_{j\ge0}T_{B,C}^j([\neg B]f)
\end{equation}
where $W=\wh B C$ and the series converges absolutely at each state.
\end{lemma}

\subsection{Couplings and relational validity}

\begin{definition}[Coupling and lifting {\cite{BartheEtAl2015,SunZhaoMingalieva2026}}]
Let $\mu\in\Dist(A)$, $\nu\in\Dist(B)$ and $R\subseteq A\times B$.
For $\gamma\in\Dist(A\times B)$, its two marginals are
$\pi_1(\gamma)(u)=\sum_v\gamma(u,v)$ and
$\pi_2(\gamma)(v)=\sum_u\gamma(u,v)$. Put
\begin{align*}
 \cp(\mu,\nu)&=\{\gamma\in\Dist(A\times B):
        \pi_1(\gamma)=\mu,\ \pi_2(\gamma)=\nu\},\\
 (\mu,\nu)\in R^\#&\ \Longleftrightarrow\
 \exists\gamma\in\cp(\mu,\nu)\quad \supp(\gamma)\subseteq R.
\end{align*}
The elements of $\cp(\mu,\nu)$ are the \emph{couplings} of $\mu$ and
$\nu$, and $R^\#$ is the \emph{lifting} of $R$.
\end{definition}
 
The lifting $R^\#$ relates subdistributions, whereas $R$ relates states.
We will use two elementary properties of couplings
and relational liftings
\cite{Lindvall2002,BartheEtAl2015,SunZhaoMingalieva2026}.
First, two subdistributions $\mu\in\Dist(A)$ and
$\nu\in\Dist(B)$ admit a coupling if and only if
they have the same total mass.
Second, relational lifting is monotone with respect
to set inclusion. More precisely, for any two
relations $R,R'\subseteq A\times B$,
$
    R\subseteq R'
    \ \Longrightarrow\
    R^\#\subseteq (R')^\#.
$

For a concrete coupling, take $\mu(u_1)=\mu(u_2)=1/2$ and
$\nu(v_1)=1/3,\nu(v_2)=2/3$, with all other entries zero. Suppose the
only forbidden pair on these supports is $(u_2,v_1)$. The row sums and
column sums then force the following matrix:
\[
 \begin{array}{c|cc|c}
 &v_1&v_2&\pi_1\\ \hline
 u_1&1/3&1/6&1/2\\
 u_2&0&1/2&1/2\\ \hline
 \pi_2&1/3&2/3&1
 \end{array}
\]
All mass in the first column must come from the first row. That row has
$1/6$ left for the second column. A product of the two marginals would
put $1/6$ on the forbidden pair. Thus the support restriction matters
even after both marginals have been fixed.

\begin{definition}[PRHL validity]\label{valid}
A   PRHL judgment has the form
$\goal$. Define
\[
 \models\goal\quad\Longleftrightarrow\quad
 \forall s,t\in\St\ \forall\eta\ \bigl((s,t)\models_\eta\varphi\ \Longrightarrow\
       (\sem C s,\sem D t)\in(\sem\psi_\eta)^\#\bigr).
\]
\end{definition}

\section{From couplings to expectation tests}\label{sec:tests}

\subsection{A finite-set characterization of couplings}

By the semantics of PRHL, establishing the validity of
a relational judgment requires showing the existence
of a coupling of two output subdistributions whose
support is contained in the relation specified by
the postcondition. Directly constructing such a coupling
can be difficult, particularly when the two programs
have different syntactic structures. We therefore seek
an equivalent characterization that involves only the
two marginal subdistributions.

A classical result addressing this question is
Strassen's theorem~\cite{Strassen1965}, which
characterizes the existence of a coupling satisfying
a prescribed relation by a family of inequalities
between probabilities of events.  
For a binary relation $R\subseteq\St\times\St$
and a subset $A\subseteq\St$, let
$
    R[A]
    =
    \{v\in\St:\exists u\in A,\ (u,v)\in R\}
$
denote the relational image of $A$ under $R$.
The following lemma specializes Strassen's theorem
to subdistributions over a countable state space.
An important feature of this formulation is that
it suffices to consider finite subsets of $\St$.

\begin{lemma}[Discrete Strassen criterion]\label{hall}
Let $\mu,\nu\in\Dist(\St)$ and let
$R\subseteq\St\times\St$. Then
$(\mu,\nu)\in R^\#$ if and only if
\begin{equation}\label{H}
    \|\mu\|=\|\nu\|
    \quad\text{and}\quad
    \mu(A)\leq\nu(R[A])
    \quad\text{for every finite }A\subseteq\St.
\end{equation}
\end{lemma}

\begin{proof}
Suppose first that $(\mu,\nu)\in R^\#$. By the definition
of lifting, there exists a coupling $\gamma$ of $\mu$ and
$\nu$ supported on $R$. Since $\mu$ and $\nu$ are the
first and second marginals of $\gamma$, respectively,
we have $\|\mu\|=\|\gamma\|=\|\nu\|$.

Let $A\subseteq\St$ be finite. By the definition of
$R[A]$, if $u\in A$ and $v\notin R[A]$, then $(u,v)\notin R$.
Since $\gamma$ is supported on $R$, it follows that
$\gamma(u,v)=0$ for every such pair $(u,v)$. Consequently,
$
  \mu(A)
  =\gamma(A\times\St)
  =\gamma(A\times R[A])
  \leq\gamma(\St\times R[A])
  =\nu(R[A]).
$ This establishes \eqref{H}.

Conversely, suppose that \eqref{H} holds. We first show
that the inequality $\mu(E)\leq\nu(R[E])$ holds for
every subset $E\subseteq\St$, including infinite ones.

Since $\St$ is countable, there exists an increasing
sequence $(S_n)_{n\in\mathbb N}$ of finite subsets of
$\St$ such that $\bigcup_{n\in\mathbb N}S_n=\St$.
For an arbitrary $E\subseteq\St$, put $A_n=E\cap S_n$.
Then each $A_n$ is finite and $A_n\uparrow E$.
Moreover, $R[A_n]\uparrow R[E]$. To see this, observe
that $A_n\subseteq A_{n+1}$ implies
$R[A_n]\subseteq R[A_{n+1}]$. Furthermore, every
$v\in R[E]$ admits some $u\in E$ such that $(u,v)\in R$.
Since $u$ belongs to some $A_n$, we have $v\in R[A_n]$.
The reverse inclusion follows immediately from
$A_n\subseteq E$.

By \eqref{H}, we have $\mu(A_n)\leq\nu(R[A_n])$
for every $n\in\mathbb N$. Taking limits and using
continuity from below of both measures, we obtain
$
  \mu(E)
  =\lim_{n\to\infty}\mu(A_n)
  \leq\lim_{n\to\infty}\nu(R[A_n])
  =\nu(R[E]).
$

It remains to construct a coupling of $\mu$ and $\nu$
supported on $R$. Let $m=\|\mu\|=\|\nu\|$. If $m=0$,
then both $\mu$ and $\nu$ are the zero subdistribution,
and the zero subdistribution on $\St\times\St$ is
the required coupling.

Suppose now that $m>0$. Define $\mu'=\mu/m$ and
$\nu'=\nu/m$. Then $\mu'$ and $\nu'$ are probability
distributions on $\St$. Dividing the inequality
established above by $m$ yields
$\mu'(E)\leq\nu'(R[E])$ for every $E\subseteq\St$.

We now apply the discrete version of Strassen's
theorem~\cite{Strassen1965}. For two probability
distributions on a countable set, this theorem
states that a coupling supported on a relation
$R$ exists if and only if the probability of
every subset under the first distribution does
not exceed the probability of its relational
image under the second distribution.
Since $\St$ is countable and
$\mu'(E)\leq\nu'(R[E])$ holds for every
$E\subseteq\St$, Strassen's theorem guarantees
the existence of a probability distribution
$\pi$ on $\St\times\St$ with marginals $\mu'$
and $\nu'$ such that $\supp(\pi)\subseteq R$.

Finally, define $\gamma(u,v)=m\pi(u,v)$ for all
$u,v\in\St$. Since $\|\gamma\|=m\leq 1$, $\gamma$
is a subdistribution. Its first marginal is given by
$\sum_{v\in\St}\gamma(u,v)=m\mu'(u)=\mu(u)$,
and its second marginal is given by
$\sum_{u\in\St}\gamma(u,v)=m\nu'(v)=\nu(v)$.
Moreover, $\gamma(u,v)=0$ whenever $(u,v)\notin R$,
because $\pi$ is supported on $R$. Hence $\gamma$
witnesses $(\mu,\nu)\in R^\#$.
\end{proof}

\subsection{From event probabilities to expectation inequalities}
Fix a valuation $\eta$ and put $R=\sem\psi_\eta$.
For a finite $A\subseteq\St$, the event comparison in \eqref{H}
is equivalent to $\pair{\mu}{\mathbf 1_A}\le\pair{\nu}{\mathbf 1_{R[A]}}$.
When $\mu=\sem C s$ and $\nu=\sem D t$, this becomes
$\W_C(\mathbf 1_A)(s)\le\W_D(\mathbf 1_{R[A]})(t)$.
The same comparison must hold for every finite $A$. How can a
first-order formula over integers express all these comparisons?
The key is that we need only encode $A$. Membership in its image
can then be tested using $\psi$ itself.

\subsubsection{Arithmetic encoding of finite sets}

To quantify over finite sets of states in integer arithmetic, we need
two formulas. Given an integer, the first must tell us whether it
codes a finite set of states. Given such a code and the coordinates
of a state, the second must tell us whether the state belongs to
that set. We construct both formulas in two steps. First we encode
each state by a natural number. We then encode a finite set by listing
the codes of its members and encoding the resulting sequence.
We use Cantor's pairing function and G\"odel's $\beta$-function
\cite[Section~9.1]{Marks2024Computability}. 

\paragraph{Encoding a single state.}
Recall the ordering $\bar X=(X_1,\ldots,X_k)$ fixed in
Section~\ref{sec:assert}. A state $s$ is determined by the tuple
$s(\bar X)=(s(X_1),\ldots,s(X_k))$. To encode its coordinates,
we map each integer $m$ to the natural number $\mathrm{enc}(m)=2m$
if $m\geq0$ and $\mathrm{enc}(m)=-2m-1$ otherwise.  The inverse $\mathrm{dec}(n)$ is $n/2$ for even
$n$ and $-(n+1)/2$ for odd $n$.

Cantor's pairing function $\kappa(m,n)=(m+n)(m+n+1)/2+n$ is a
bijection from $\N^2$ to $\N$. 
Repeated pairing encodes a tuple of any fixed length. Put
$\kappa_0^*()=0$ and $\kappa_1^*(m_1)=m_1$. For $j\geq1$, put
$\kappa_{j+1}^*(m_1,\ldots,m_{j+1})
=\kappa(\kappa_j^*(m_1,\ldots,m_j),m_{j+1})$.
Since the number $k$ of program variables is fixed, we can recover
all coordinates of a state by undoing the pairings and applying
$\mathrm{dec}$ to each coordinate.

The code of $s\in\St$ is
$\ulcorner s\urcorner=\kappa_k^*(\mathrm{enc}(s(X_1)),\ldots,
\mathrm{enc}(s(X_k)))$. For a tuple $\bar m=(m_1,\ldots,m_k)$
of  integers and a natural number $n$, let
$\mathrm{State}(\bar m,n)$ abbreviate
$n=\kappa_k^*(\mathrm{enc}(m_1),\ldots,\mathrm{enc}(m_k))$. 
Intuitively, $\mathrm{State}(\bar m,n)$ states that
  $n$ is the   code of
the program state whose coordinates are given by
  $m_1,\ldots,m_k$.

\paragraph{Encoding a sequence of state codes.}
A finite set may contain arbitrarily many states, so we must also
record the size of the set. For $b,c,i\in\N$ with $c>0$, let
$\beta(b,c,i)=b\bmod(1+(i+1)c)$. By G\"odel's $\beta$-lemma
\cite[Lemma~9.2]{Marks2024Computability}, for every finite sequence
$(n_0,\ldots,n_{m-1})$ of natural numbers there exist $b,c\in\N$
with $c>0$ such that $\beta(b,c,i)=n_i$ for all $0\leq i<m$.
We take $a=\kappa_3^*(m,b,c)$ as a code of this sequence.
Decoding $a$ recovers $m,b,c$. The length $m$ specifies which
indices are in range, and $\beta(b,c,i)$ recovers the entry at
each such index.  

The formula $\mathrm{Entry}(a,i,n)$ holds exactly when
there exist $m,b,c\in\N$ such that $a=\kappa_3^*(m,b,c)$,
$c>0$, $0\leq i<m$ and $n=\beta(b,c,i)$. Intuitively, $\mathrm{Entry}(a,i,n)$ states
that    $n$ is the entry at position $i$
of the finite sequence encoded by $a$. 
Let $\fin(a)$ be the formula which holds when there exist $m,b,c\in\N$ such that $ a=\kappa_3^*(m,b,c)$, $ c>0$ and 
$
 \forall x\,(0\le x<m\Rightarrow
 \exists\bar y \,\mathrm{State}(\bar y,\beta(b,c,x))) .
$
Intuitively, $\fin(a)$ states that  
$a$ encodes a finite sequence in which every
entry is the code of a program state. 
Ignoring the
order and multiplicity of the entries, this sequence
represents a finite set of program states.
Let $A_a$ be the set of states
whose codes occur in the sequence coded by $a$. Otherwise, put
$A_a=\varnothing$. 

For a tuple $\bar u$ of $k$ fresh logical
variables, define the membership formula by
\[
 \bar u\in \mathcal  A_a\quad\equiv\quad
 \fin(a)\land\exists x,y\in\N\,
 (\mathrm{Entry}(a,x,y)\land\mathrm{State}(\bar u,y)).
\]
The two predicates in the membership test share the variable $y$.
The first selects an entry of the sequence, and the second checks
that this entry is the code of the proposed state. Thus, whenever
  $\eta(\bar u)=s(\bar X)$, we have
$\Z,\eta\models(\bar u\in \mathcal A_a)$ if and only if $s\in A_a$.
The conjunct $\fin(a)$ makes the formula false for every
state when the code is invalid. A valid code of the empty sequence
also yields the empty set, since no index is in range.

\begin{example}

Consider again the single variable $X$ and the states $s_i$ with
$s_i(X)=i$. The states $s_0$ and $s_1$ have codes $0$ and $2$,
respectively. To encode $\{s_0,s_1\}$, take the sequence $(0,2)$.
We may choose $b=2$ and $c=1$, since $\beta(2,1,0)=2\bmod 2=0$
and $\beta(2,1,1)=2\bmod 3=2$. With $m=2$ this gives
$a=\kappa_3^*(2,2,1)=\kappa(12,1)=92$.
To check that $s_1\in A_{92}$, take $i=1$ and $y=2$ in the
membership formula. The entry at index $1$ is $2$, which is the
code of $s_1$. In contrast, $s_{-1}$ has code $1$, which occurs
at neither index.

\end{example}

The key point for applying Lemma~\ref{hall} is that every finite set has
at least one code. Suppose that $P$ is a property of finite sets
and that a single arithmetic formula $\theta(x)$ expresses
$P(A_a)$ at every valid code $a$. Then
\[
 \bigl(\forall A\subseteq_{\mathrm{fin}}\St\;\;P(A)\bigr)
 \quad\Longleftrightarrow\quad
 \Z\models\forall x \,\bigl(\fin(x)\Rightarrow\theta(x)\bigr).
\]
Indeed, each valid code denotes a finite set, and  
there is a valid code for any given finite set.
Reordering or repeating entries changes neither the decoded set
nor the truth of the property.  

Having encoded finite sets of states as natural numbers,
we now consider how computations on these codes can be
expressed in first-order arithmetic. The following
representability result provides the foundation for
the arithmetic representation of program semantics
in Section~\ref{sec:unary}.

\begin{lemma}[Arithmetic representation
{\cite[Lemma~9.4]{Marks2024Computability}}]
\label{coding}
 For every partial computable function
    $f:\N^k\rightharpoonup\N$ there is an effectively constructible
    formula $\theta_f(\bar x,y)$, with $\bar x=(x_1,\ldots,x_k)$,
    such that for every valuation $\eta$ into $\N$,
    $\N,\eta\models\theta_f(\bar x,y)$ holds precisely when
    $f(\eta(\bar x))$ is defined and equals $\eta(y)$.
 
\end{lemma}

We use Lemma~\ref{coding} in integer arithmetic by restricting
each quantifier over $\N$ to nonnegative integers. For example,
$\exists x\,\theta$ becomes $\exists x\,(x\geq0\land\theta')$,
where $\theta'$ is the translation of $\theta$.
We encode signed inputs and outputs using $\mathrm{enc}$, whose graph
is definable by the two cases above. We encode a rational by an integer
numerator and a positive denominator, and finite lists by sequence codes.
When an operation must return a single code, we fix a computable choice
of encoding. For instance, a search for a suitable pair $(b,c)$ in
increasing order of its pairing code terminates by G\"odel's
$\beta$-lemma. These conventions give an effective translation of
computable operations on the encoded objects into graph formulas over $\Z$.

\subsection{Canonical expectation tests}
We package the two mass comparisons and the event comparisons of Lemma \ref{hall}
 into one assertion. Its index determines which pair of expectations to
compare. A restriction selects the indices at which the comparison
is required.

\begin{definition}[Expectation-test assertion]\label{family}
Fix a context $\zz$ and a fresh logical variable $x$.
An \emph{expectation-test assertion} is a triple
$\test=(d,(f_i)_{i\in\Z},(g_i)_{i\in\Z})$, abbreviated $(d,f_i,g_i)$,
satisfying the following conditions.
\begin{enumerate}
    \item The \emph{index restriction} $d(x,\zz)$ is an arithmetic
    formula. At valuation $\eta$ its enabled indices form the set
    $I_\eta=\{i\in\Z:\Z,\eta[x\mapsto i]\models d(x,\zz)\}$.
    \item   For fixed $i,\eta$,
    both $f_i(\cdot,\eta)$ and $g_i(\cdot,\eta)$ map $\St$ to $\R$.

    \item Both families are uniformly bounded.
\end{enumerate}

\end{definition}

 Let $\mu,\nu\in\Dist(\St)$ be two subdistributions.
For a fixed valuation $\eta$, we say that $(\mu,\nu)$
\emph{satisfies} $\test$, written
$(\mu,\nu)\models_\eta\test$, if
$
    \forall i\in I_\eta,\
    \pair{\mu}{f_i(\cdot,\eta)}
    \leq
    \pair{\nu}{g_i(\cdot,\eta)}.
$
Each enabled index $i$ specifies a single comparison between
two expectations. The assertion $\test$ requires all these
comparisons to hold simultaneously. If $I_\eta$ is empty, the
assertion is satisfied by every pair of subdistributions.

The index value $i$ and the valuation $\eta$ are shared by
the two families. However, $f_i(s,\eta)$ depends only on the
left state $s$, whereas $g_i(t,\eta)$ depends only on the right
state $t$. This separation allows the two expectations to be
transformed independently by the weakest-preexpectation
transformers of the corresponding programs.

For example, let $A,B\subseteq\St$ and set $d(x)\equiv(x=0)$,
$f_i(s)=[s\in A]$, and $g_i(t)=[t\in B]$. Only index $0$ is enabled,
so $(\mu,\nu)\models_\eta\test$ holds exactly when $\mu(A)\leq\nu(B)$.
Enabling several indices lets us impose several such comparisons at once.

At the semantic level, the families $f_i$ and $g_i$ need only
satisfy the boundedness requirement above. For their use in
the proof system, we additionally require that each family
admit a uniform arithmetic representation. In particular, a single arithmetic
formula must represent the entire family $(f_i)_{i\in\Z}$,  and similarly for $(g_i)_{i\in\Z}$.

\begin{definition}[Canonical family]\label{canonical}
Let $\psi$ be a  relational assertion.
For $a\in\Z$,   put
$F_a(s)=[s\in A_a]$ and $G_a(t,\eta)=[t\in\sem\psi_\eta[A_a]]$.
The \emph{canonical family} of $\psi$ is
$\test_\psi=(d,f_i,g_i)$, where
$d(x)\equiv(x=0)\lor(x=1)\lor
(x\geq2\land\fin(x-2))$ and, for $i\in\Z$,
\[
 (f_i,g_i)=
 \begin{cases}
 (1,1) & \text{if }i=0,\\
 (-1,-1) & \text{if }i=1,\\
 (F_{i-2},G_{i-2}) & \text{if }i\geq2\text{ and }\fin(i-2),\\
 (0,0) & \text{otherwise}.
 \end{cases}
\]

\end{definition}

The two constant tests enforce equality of total masses.
The pair $(1,1)$ requires $\|\mu\|\leq\|\nu\|$, and $(-1,-1)$
requires the reverse inequality. For program outputs, these masses
are the termination probabilities. The negative constant lets us
express both comparisons in the same direction and motivates the use
of bounded signed expectations below.

Even when $\sem\psi_\eta[A_a]$ is infinite, its membership test
uses only the code of $A_a$.  
Note that $G_a(t,\eta)=1$ if and only if there
exists a state $s\in A_a$ such that
$(s,t)\models_\eta\psi$. This condition can be
expressed in first-order arithmetic by the formula
$\exists\bar u\,(\bar u\in \mathcal  A_a\land
\psi^{\mathrm{ar}}_{\bar u,\bar v})$.
More precisely, let $\eta'$ extend $\eta$ by
assigning $a$ to $\alpha$ and $v(\bar X)$ to
$\bar v$. Then $G_a(v,\eta)=1$ if and only if
$\Z,\eta'\models
\exists\bar u\,(\bar u\in \mathcal A_\alpha\land
\psi^{\mathrm{ar}}_{\bar u,\bar v})$.
Since all left-state coordinates are bound by
the existential quantifier, the free variables
of this formula are among $\alpha$, $\bar v$
and $\zz$. Hence $G_a$ is an expectation on
the right state space, parameterized by the
finite-set code and the logical parameters.

\begin{lemma}[Characterization of lifting by expectation tests]\label{tests}
For any $\mu,\nu\in\Dist(\St)$ and valuation $\eta$,
$
 (\mu,\nu)\in(\sem\psi_\eta)^\#
 \ \Longleftrightarrow\ (\mu,\nu)\models_\eta\test_\psi .
$
In particular, for $\mu=\sem C s$ and $\nu=\sem D t$ the right side is
\begin{equation}\label{comp}
 \forall i\in I_\eta\quad \W_C(f_i)(s,\eta)\le\W_D(g_i)(t,\eta).
\end{equation}
\end{lemma}

\begin{proof}
Fix two subdistributions $\mu,\nu\in\Dist(\St)$ and
a valuation $\eta$. Write $R=\sem\psi_\eta$ and let
$\test_\psi=(d,f_i,g_i)$ be the canonical family
associated with $\psi$.

By Definition~\ref{family}, $(\mu,\nu)\models_\eta
\test_\psi$ holds if and only if
$\pair{\mu}{f_i(\cdot,\eta)}
\leq\pair{\nu}{g_i(\cdot,\eta)}$
for every enabled index $i\in I_\eta$.
By Definition~\ref{canonical}, the enabled indices
consist of $0$, $1$, and all integers of the form
$a+2$, where $a$ is a valid code for a finite subset
of $\St$. We consider these tests in turn.

\smallskip
\noindent
\emph{Equality of total masses.}
For $i=0$, both $f_0$ and $g_0$ are the constant
function $1$. Since
$\pair{\mu}{1}=\sum_{u\in\St}\mu(u)=\|\mu\|$
and similarly $\pair{\nu}{1}=\|\nu\|$, the test
at index $0$ is equivalent to
$\|\mu\|\leq\|\nu\|$.

For $i=1$, both $f_1$ and $g_1$ are the constant
function $-1$. By linearity of expectation,
$\pair{\mu}{-1}=-\|\mu\|$ and
$\pair{\nu}{-1}=-\|\nu\|$.
Hence the test at index $1$ is equivalent to
$-\|\mu\|\leq-\|\nu\|$, or equivalently,
$\|\nu\|\leq\|\mu\|$.
Together, the two tests hold if and only if
$\|\mu\|=\|\nu\|$.

\smallskip
\noindent
\emph{Inequalities for finite sets.}
Let $a$ be a valid code for a finite subset $A_a$
of $\St$ and consider the enabled index $i=a+2$.
By Definition~\ref{canonical}, we have
$f_i(u,\eta)=F_a(u)=[u\in A_a]$ and
$g_i(v,\eta)=G_a(v,\eta)=[v\in R[A_a]]$.
It follows that
\[
\begin{aligned}
    \pair{\mu}{F_a}
    &=\sum_{u\in\St}\mu(u)[u\in A_a]
      =\sum_{u\in A_a}\mu(u)
      =\mu(A_a),\\
    \pair{\nu}{G_a(\cdot,\eta)}
    &=\sum_{v\in\St}\nu(v)[v\in R[A_a]]
      =\sum_{v\in R[A_a]}\nu(v)
      =\nu(R[A_a]).
\end{aligned}
\]
These identities hold even when $R[A_a]$ is
infinite, since $\nu$ is a subdistribution and
the corresponding sum converges.
Thus, the test at index $a+2$ is equivalent to
$\mu(A_a)\leq\nu(R[A_a])$.

Every finite subset
$A\subseteq\St$ admits a natural-number code $a$
such that $A_a=A$. Conversely, every valid code
determines a finite subset of $\St$. Although
different codes may represent the same finite set,
they induce identical indicator functions and
hence identical expectation inequalities.
Consequently, all enabled tests with $i\geq 2$
hold if and only if
$\mu(A)\leq\nu(R[A])$ for every finite
$A\subseteq\St$.

Combining the two classes of tests, we conclude
that $(\mu,\nu)\models_\eta\test_\psi$ holds
if and only if both conditions in \eqref{H}
are satisfied. By Lemma~\ref{hall}, this is
equivalent to $(\mu,\nu)\in R^\#$.
Since $R=\sem\psi_\eta$, the desired equivalence
follows.

\smallskip
\noindent
\emph{Weakest preexpectations.}
Finally, suppose that $\mu=\sem C s$ and
$\nu=\sem D t$. By the definition of the
weakest-preexpectation transformer, for every
enabled index $i\in I_\eta$, we have
\[
\begin{aligned}
    \pair{\mu}{f_i(\cdot,\eta)}
    &=\pair{\sem C s}{f_i(\cdot,\eta)}
      =\W_C(f_i)(s,\eta),\\
    \pair{\nu}{g_i(\cdot,\eta)}
    &=\pair{\sem D t}{g_i(\cdot,\eta)}
      =\W_D(g_i)(t,\eta).
\end{aligned}
\]
Substituting these identities into the satisfaction
condition for $\test_\psi$ yields \eqref{comp}.
\end{proof}

\section{Arithmetic expressiveness and unary reasoning}\label{sec:unary}
Lemma~\ref{tests} raises two questions. Can one arithmetic formula
represent a whole family of weakest preexpectations? Can one finite
derivation establish its exact values? We answer the first question
using strict lower cuts and the second by characterizing exact
loop invariants.

\subsection{Arithmetic representations of expectations}\label{sec:arithrep}

\subsubsection{Rational lower cuts}
To compare two real numbers it suffices to ask whether each rational
strictly below the first is also strictly below the second. Each such
query uses only two integers, a numerator and a positive denominator.

\begin{definition}[Arithmetic expectations]\label{cutdef}
Let $\Delta(\bar x)$ define a domain $D_\Delta\subseteq\Z^k$.
A valuation $\eta$ is admissible if $\Z,\eta\models\Delta(\bar x)$.
A function $f:D_\Delta\to\R$ is an \emph{arithmetic expectation}
if it has rational bounds $l\le f\le b$ and a first-order formula
$L_f(\bar x,p,q)$ such that, for every $\bar a\in D_\Delta$,
$m\in\Z$ and $n\in\N_{>0}$,
$
 \Z\models L_f(\bar a,m,n)\ \Longleftrightarrow\  m/n<f(\bar a).
$

\end{definition}

The triple $(l,b,L_f)$ represents $f$. Its cut formula $ L_f$ has no free
variables other than those among $\bar x,p,q$.
For a triple $(l,b,L)$ with rational $l\leq b$ and the same
free-variable convention, write $L_\eta(m/n)$ for
$\Z,\eta[p\mapsto m,q\mapsto n]\models L$ with $n>0$.
The \emph{cut conditions} on $(l,b,L)$ are the following requirements
at every admissible valuation $\eta$.
\begin{enumerate}
\item Equal fractions give the same truth value, so
$C_{L,\eta}=\{r\in\Q:L_\eta(r)\}$ is well defined.
\item Every rational below $l$ belongs to $C_{L,\eta}$, and none
at or above $b$ does.
\item If $t\in C_{L,\eta}$ and $r<t$ is rational, then $r\in C_{L,\eta}$.
\item $C_{L,\eta}$ has no greatest element.
\end{enumerate}

The cut conditions let us check a proposed representation without
first specifying a function. As Lemma~\ref{cutorder} shows, these conditions uniquely determine the real number $x=\sup C_{L,\eta}$.

\paragraph{Domains in program judgments.}
A parameter context $(\zz,\Delta)$ consists of a finite
tuple $\zz$ of distinct logical variables and an arithmetic
formula $\Delta(\zz)$ specifying the admissible values
of these variables.
In a program judgment, an expectation may depend on both
the program state and the logical parameters.
If $\bar x$ denotes the tuple of state coordinates,
then such an expectation has the form $f(\bar x,\zz)$,
where $\bar x$ ranges over all states and $\zz$ ranges
over all tuples satisfying $\Delta(\zz)$.
The logical parameters remain unchanged during program
execution.

\paragraph{Indicator functions as arithmetic expectations.}
We now show that the indicator functions used in the
canonical family of Definition~\ref{canonical} are
arithmetic expectations.
Let $Q(\bar x)$ be an arithmetic formula.
Its indicator function is defined by
\[
 [Q](\bar x)=
 \begin{cases}
  1 & \text{if } Q(\bar x) \text{ holds},\\
  0 & \text{otherwise}.
 \end{cases}
\]
Clearly, $0\leq [Q](\bar x)\leq 1$.
By Definition~\ref{cutdef}, it remains to construct
an arithmetic formula expressing
$p/q<[Q](\bar x)$ for $q>0$.

There are two cases.
If $Q(\bar x)$ holds, then $[Q](\bar x)=1$, and hence
$
 \frac{p}{q}<[Q](\bar x)
 \ \Longleftrightarrow\  p<q.
$
Otherwise, $[Q](\bar x)=0$, and hence
$
 \frac{p}{q}<[Q](\bar x)
 \ \Longleftrightarrow\  p<0.
$
Combining these two cases, we obtain the cut formula
$
 L_{[Q]}(\bar x,p,q)\equiv
 (Q(\bar x)\land p<q)
 \lor
 (\neg Q(\bar x)\land p<0).
$
Thus $(0,1,L_{[Q]})$ is an arithmetic representation
of $[Q]$.

In particular, recall that the functions $F_a$ and
$G_a$ in Definition~\ref{canonical} are the indicators
of the arithmetic formulas
$
 Q_F(\bar u,\alpha)\equiv
 \bar u\in\mathcal A_\alpha
$
and
$
 Q_G(\bar v,\alpha,\zz)\equiv
 \exists\bar u\,
 (\bar u\in\mathcal A_\alpha\land
 \psi^{\mathrm{ar}}_{\bar u,\bar v}),
$
respectively, when $\alpha$ is assigned the value $a$.
Applying the above construction to $Q_F$ and $Q_G$
yields arithmetic representations of $F_a$ and $G_a$.
Moreover, since $\alpha$ occurs as a free variable
in these formulas, a single pair of cut formulas
represents the entire family of functions $F_a$ and
$G_a$ as $a$ ranges over all valid finite-set codes.

\subsubsection{Interpreting and comparing cuts}
We have just seen how an arithmetic expectation can be
represented by a rational lower cut.
Conversely, given a triple $(l,b,L)$ satisfying the
cut conditions, we need to establish that it represents
a unique real-valued function.
Moreover, to reason about inequalities between
expectations within first-order arithmetic, we need
to express the order between their values in terms
of their cut formulas.
The following lemma addresses both issues by recalling
two elementary properties of Dedekind cuts.
For their use in representing expectations, see
Batz et al.~\cite[Section~8]{BatzEtAl2021}.

\begin{lemma}[Cut interpretation]\label{cutorder}
For every triple $(l,b,L)$ satisfying the cut
conditions  and every
admissible valuation $\eta$, there exists a unique
real number $x\in[l,b]$ such that
$C_{L,\eta}=\{r\in\Q:r<x\}$.
Moreover, for any two real numbers $x,y\in\R$,
let $D_x=\{r\in\Q:r<x\}$ and $D_y=\{r\in\Q:r<y\}$
be their respective strict lower cuts.
Then $x\leq y$ if and only if $D_x\subseteq D_y$.

\end{lemma}

\begin{proof}
Fix an arbitrary admissible valuation $\eta$ and
let $(l,b,L)$ be a triple satisfying the   cut
conditions. Write
$D=C_{L,\eta}=\{r\in\Q:L_\eta(r)\}$.

\smallskip
\noindent
\emph{Existence.}
By condition~(1), membership in $D$ is independent
of the choice of the numerator and denominator
representing a rational number. Hence $D$ is a
well-defined subset of $\Q$.

By condition~(2), every rational number strictly
below $l$ belongs to $D$, and no rational number
greater than or equal to $b$ belongs to $D$.
In particular, $l-1\in D$, so $D$ is nonempty.
Moreover, $b$ is an upper bound of $D$.
By the least upper bound property of $\R$,
the supremum $x=\sup D$ therefore exists and
satisfies $x\leq b$.

We also have $l\leq x$. Indeed, if $x<l$, then
by the density of $\Q$ in $\R$, there exists
$r\in\Q$ such that $x<r<l$.
Condition~(2) implies that $r\in D$, contradicting
the fact that $x$ is an upper bound of $D$.
Consequently, $x\in[l,b]$.

We next show that $D$ is precisely the strict
lower cut of $x$, that is,
$D=\{r\in\Q:r<x\}$.

First, let $r\in\Q$ satisfy $r<x$. Since
$x=\sup D$, there exists some $t\in D$ such
that $r<t$. Otherwise, $r$ would be an upper
bound of $D$ strictly smaller than its supremum.
By condition~(3), $D$ is downward closed, and
hence $r\in D$.

Conversely, let $r\in D$. By condition~(4),
$D$ has no greatest element. Thus there exists
some $t\in D$ such that $r<t$. Since $x$ is an
upper bound of $D$, we have $r<t\leq x$,
and therefore $r<x$.
This establishes the desired equality.

\smallskip
\noindent
\emph{Uniqueness.}
Suppose that another real number $y$ satisfies
$D=\{r\in\Q:r<y\}$. If $x\neq y$, assume
without loss of generality that $x<y$.
By the density of $\Q$ in $\R$, there exists
$r\in\Q$ such that $x<r<y$.
Since $r<y$, we have $r\in D$.
However, since $x<r$, we also have $r\notin D$,
a contradiction. Hence $x=y$.

\smallskip
\noindent
\emph{Order preservation.}
Let $x,y\in\R$ be the values represented by
two cut formulas at the same admissible valuation
$\eta$, and let $D_x$ and $D_y$ be their
respective strict lower cuts.
We show that $x\leq y$ if and only if
$D_x\subseteq D_y$.

Suppose first that $x\leq y$. For every
$r\in D_x$, we have $r<x\leq y$, and hence
$r\in D_y$. Thus $D_x\subseteq D_y$.

Conversely, suppose that $D_x\subseteq D_y$.
If $x>y$, then there exists $r\in\Q$ such that
$y<r<x$. It follows that $r\in D_x$ but
$r\notin D_y$, contradicting the assumed
inclusion. Therefore $x\leq y$.

Since $\eta$ was arbitrary, the result holds
for every admissible valuation.
\end{proof}

Let $f$ and $g$ be arithmetic expectations over the
same domain $D_\Delta$, with respective cut formulas
$L_f$ and $L_g$. By Lemma~\ref{cutorder}, the
pointwise comparison of $f$ and $g$ can be expressed
by the arithmetic formula
\[
    (f\leq g)(\bar x)
    \equiv
    \forall p,q\,
    \bigl(
        (q>0\land L_f(\bar x,p,q))
        \Rightarrow L_g(\bar x,p,q)
    \bigr).
\]
Indeed, for every admissible valuation $\eta$,
$f(\eta(\bar x))\leq g(\eta(\bar x))$ holds if and only if
$C_{L_f,\eta}\subseteq C_{L_g,\eta}$, which is exactly what
$\Z,\eta\models(f\leq g)(\bar x)$ expresses.
Similarly, equality is expressed by mutual comparison:
$
    (f=g)(\bar x)
    \equiv
    (f\leq g)(\bar x)\land(g\leq f)(\bar x).
$

\paragraph{Arithmetic validity.}
Throughout the remainder of this paper, we use
$\ar\theta$ to express the validity of an arithmetic
formula $\theta$ in the standard structure of
integer arithmetic. More precisely, let $\bar x$
be the tuple of all free variables of $\theta$.
We write $\ar\theta$ if
$\Z\models\forall\bar x\,\theta$.
When the logical parameters $\zz$ are subject to
a domain restriction $\Delta(\zz)$, arithmetic
validity is understood relative to this restriction.
In this case, $\ar\theta$ means that the universal
closure of $\Delta(\zz)\Rightarrow\theta$ holds
in the standard structure of integer arithmetic.

For a relational assertion $\varphi$, we write
$\ar\varphi^{\mathrm{ar}}_{\ssv,\ttv}$ using the translation of
Section~\ref{sec:assert}. Here $\ssv,\ttv$ are disjoint tuples of
fresh logical variables for the left and right input coordinates.
The translation leaves
the logical parameters $\zz$ unchanged. In particular, if $\eta'$
agrees with $\eta$ except that it assigns $s(\bar X)$ to $\ssv$ and
$t(\bar X)$ to $\ttv$, then $(s,t)\models_\eta\varphi$ if and only if
$\Z,\eta'\models\varphi^{\mathrm{ar}}_{\ssv,\ttv}$.
Whenever a comparison is asserted over the entire
domain, we take its universal closure under the
domain restriction. For example,
$
    \ar f\leq g
    \ \Longleftrightarrow\
    \ar\forall\bar x\,
    \bigl(
        \Delta(\bar x)\Rightarrow(f\leq g)(\bar x)
    \bigr).
$

Cut conditions   can likewise be expressed
in first-order integer arithmetic by representing
rational numbers as pairs of integers with positive
denominators and using cross multiplication.
Consequently, neither quantification over real numbers
nor a supremum operator is required in the assertion
language.

\subsubsection{Closure under arithmetic operations}
The construction of weakest preexpectations
requires various operations on expectations,
including addition, subtraction, rational scaling,
case distinctions and substitution.
To carry out these constructions within first-order
integer arithmetic, we must ensure that these
operations preserve arithmetic representability.
Moreover, the representations of the resulting
expectations must be effectively constructible
from those of the original expectations.
The following lemma establishes these closure
properties.

\begin{lemma}[Arithmetic operations]\label{arithops}
Arithmetic expectations are closed effectively under finite sums,
differences, rational scaling, maximum, arithmetic case distinctions
and substitution along total computable maps into the stated domain.
\end{lemma}

 \begin{proof}
Let $f$ and $g$ be arithmetic expectations over
the same domain $D_\Delta$, with respective
representations $(l_f,b_f,L_f)$ and
$(l_g,b_g,L_g)$.
To establish effective closure under each of the
operations in the statement, we show how to
construct rational bounds and a cut formula for
the resulting expectation from the given
representations.

For simplicity, we suppress the common arguments
$\bar x$ of the expectations and their cut formulas.
For a rational number $r=m/n$ with $n>0$, we write
$L_f(r)$ for $L_f(\bar x,m,n)$, and similarly for
$L_g(r)$.
Thus, at every admissible valuation,
$L_f(r)$ holds if and only if $r<f$, and
$L_g(r)$ holds if and only if $r<g$.
Throughout the proof, quantification over rational
numbers abbreviates quantification over pairs of
integers with positive denominators.
All arithmetic operations and comparisons on
rational numbers can be expressed in first-order
integer arithmetic by cross multiplication.

\smallskip
\noindent
\emph{Rational constants.}
Every rational constant $c$ has the representation
$(c,c,L_c)$, where $L_c(r)\equiv r<c$.
Indeed, if $c=a/b$ and $r=m/n$, with $b,n>0$,
then $r<c$ is equivalent to the arithmetic
inequality $mb<an$.

\smallskip
\noindent
\emph{Finite sums.}
We first consider the sum of two arithmetic
expectations $f$ and $g$.
We claim that, for every $r\in\Q$,
$r<f+g \iff \exists p,q\in\Q\, (p<f\land q<g\land r<p+q)$.
Suppose first that $r<f+g$.
Then $r-g<f$.
By the density of $\Q$ in $\R$, there exists
$p\in\Q$ such that $r-g<p<f$.
Since $r-p<g$, we can similarly choose
$q\in\Q$ such that $r-p<q<g$.
Consequently, $p<f$, $q<g$, and $r<p+q$.

Conversely, suppose that there exist $p,q\in\Q$
such that $p<f$, $q<g$, and $r<p+q$.
Then $r<p+q<f+g$, as required.

It follows that a cut formula for $f+g$ is
$L_{f+g}(r)\equiv \exists p,q\in\Q\, \bigl(L_f(p)\land L_g(q)\land r<p+q\bigr)$.
Moreover, the given bounds on $f$ and $g$ imply
$l_f+l_g\leq f+g\leq b_f+b_g$.
Hence $f+g$ is an arithmetic expectation.
Closure under arbitrary finite sums follows by
induction on the number of summands, with the
empty sum represented by the constant zero.

\smallskip
\noindent
\emph{Differences.}
To obtain a rational lower approximation of $f-g$,
we use a rational lower approximation of $f$
and a rational upper approximation of $g$.
The latter can be expressed using the negation
of the cut formula for $g$, since
$\neg L_g(q)$ holds if and only if $g\leq q$.
We claim that, for every $r\in\Q$,
$r<f-g \iff \exists p,q\in\Q\, (p<f\land g\leq q\land r<p-q)$.
Suppose first that $r<f-g$.
Then $g<f-r$.
By the density of $\Q$ in $\R$, there exists
$q\in\Q$ such that $g<q<f-r$.
In particular, $g\leq q$ and $r+q<f$.
We can therefore choose some $p\in\Q$
satisfying $r+q<p<f$.
These choices give $p<f$, $g\leq q$, and
$r<p-q$.

Conversely, suppose that there exist $p,q\in\Q$
satisfying these three inequalities.
Since $p<f$ and $g\leq q$, we obtain
$r<p-q\leq p-g<f-g$, as required.

Consequently, a cut formula for $f-g$ is
$L_{f-g}(r)\equiv \exists p,q\in\Q\, \bigl(L_f(p)\land\neg L_g(q)\land r<p-q\bigr)$.
The corresponding rational bounds are
$l_f-b_g\leq f-g\leq b_f-l_g$.
Thus $f-g$ is an arithmetic expectation.

\smallskip
\noindent
\emph{Rational scaling.}
Let $c\in\Q$.
We distinguish three cases according to the
sign of $c$.

If $c>0$, then $r<cf$ if and only if $r/c<f$.
Hence we may define
$L_{cf}(r)\equiv L_f(r/c)$.
Since $c$ is a positive rational constant,
the numerator and denominator of $r/c$ can be
computed effectively from those of $r$.
The corresponding bounds are
$cl_f\leq cf\leq cb_f$.

If $c=0$, then $cf$ is the constant zero,
which is an arithmetic expectation.

Finally, if $c<0$, then $-c>0$ and
$cf=0-((-c)f)$.
The preceding constructions for positive rational
scaling and subtraction therefore yield a cut
formula for $cf$.
In this case, the bounds are
$cb_f\leq cf\leq cl_f$.
Thus arithmetic expectations are closed under
rational scaling.

\smallskip
\noindent
\emph{Maximum.}
For every $r\in\Q$, we have
$r<\max\{f,g\}$ if and only if $r<f$ or $r<g$.
It follows that
$L_{\max\{f,g\}}(r)\equiv L_f(r)\lor L_g(r)$.
Furthermore,
$\max\{l_f,l_g\}\leq\max\{f,g\}
\leq\max\{b_f,b_g\}$.
Both bounds are rational and can be computed
effectively from the given bounds.

\smallskip
\noindent
\emph{Arithmetic case distinctions.}
Let $Q(\bar x)$ be an arithmetic formula and
let $h$ be the expectation that takes the value
of $f$ whenever $Q$ holds and the value of $g$
otherwise.
For every admissible valuation and every
$r\in\Q$, the inequality $r<h$ holds if and only
if either $Q$ holds and $r<f$, or $Q$ does not
hold and $r<g$.
Hence a cut formula for $h$ is
$L_h(r)\equiv (Q\land L_f(r))\lor (\neg Q\land L_g(r))$.
Since the value of $h$ is always either the value
of $f$ or that of $g$, we have
$\min\{l_f,l_g\}\leq h\leq\max\{b_f,b_g\}$.
Thus $h$ is an arithmetic expectation.
Closure under finite arithmetic case distinctions
follows by repeated application of this construction.

\smallskip
\noindent
\emph{Substitution along total computable maps.}
Let $D_{\Delta'}$ be an arithmetic domain and
let $T:D_{\Delta'}\to D_\Delta$ be a total
computable map.
We show that the composition $f\circ T$ is
an arithmetic expectation on $D_{\Delta'}$.

By Lemma~\ref{coding}, the graph of $T$ can
be represented by an arithmetic formula
$\mathrm{Graph}_T(\bar y,\bar x)$ such that,
for every $\bar y\in D_{\Delta'}$,
$\mathrm{Graph}_T(\bar y,\bar x)$ holds if and
only if $\bar x=T(\bar y)$.
Since $T$ is total and single-valued, every
admissible input $\bar y$ has a unique output
$\bar x$ satisfying this formula.
Moreover, this output belongs to $D_\Delta$,
so the cut formula for $f$ is applicable to it.

We can therefore express $r<(f\circ T)(\bar y)$
by existentially quantifying over the output
of $T$ and applying the cut formula for $f$
to that output.
More precisely, define
\[
 L_{f\circ T}(\bar y,p,q)\equiv
 \exists\bar x\,
 \bigl(
   \mathrm{Graph}_T(\bar y,\bar x)
   \land L_f(\bar x,p,q)
 \bigr).
\]
For every $q>0$, the uniqueness of the output
of $T$ ensures that this formula holds if and
only if $L_f(T(\bar y),p,q)$ holds, which is
equivalent to $p/q<f(T(\bar y))$.
Furthermore, the original bounds on $f$ remain
valid under substitution, since
$l_f\leq f(T(\bar y))\leq b_f$
for every $\bar y\in D_{\Delta'}$.

\smallskip
In each of the above constructions, both the
rational bounds and the cut formula for the
resulting expectation can be obtained effectively
from the given representations and, in the case
of substitution, from a description of the
computable map.
All the resulting cut formulas belong to
first-order integer arithmetic.
This establishes the claimed effective closure.
\end{proof}

By Lemma~\ref{arithops}, the entire canonical family of
Definition~\ref{canonical} admits a uniform arithmetic representation.
In the indicator formulas for $F_a$ and $G_a$, substitute $\iota-2$
for the code variable $\alpha$. Arithmetic case distinctions then
supply the two constant tests and the zero values at disabled indices.
This gives one cut formula for each side, with the shared free index
$\iota$ ranging over all integers and common bounds $-1$ and $1$.

\subsection{Uniform expressiveness of weakest preexpectations}
For $f\ge0$, a strict lower bound $r<\W_C(f)(s)$ can be witnessed
by finitely many terminating executions. We first collect executions
using a common bound $N$ on each loop invocation. We then replace the
values of $f$ on the resulting list by rational lower approximations.
This gives finite witnesses for membership in the output cut.

\subsubsection{Bounded execution lists}
For a command $C$, a state $s\in\St$ and a bound $N\in\N$, the
\emph{bounded execution list} $\mathcal P_N(C,s)$ contains one entry
$(u,w)$ for each terminating execution of $C$ from $s$ in which
each invocation of a loop performs at most $N$ iterations.
Here $u\in\St$ is the final state and $w\in\Q\cap(0,1]$ is the
product of the sampling probabilities along the execution, with
empty product $1$.  
Write $\varnothing$ for the empty list and $\uplus$ for concatenation.
Let $L$ have entries $(u_i,w_i)$ for $0\le i<m$.
For rational $0<w\le1$, the list $wL$ has entries $(u_i,ww_i)$
in the same order.
Given a list $K(u)$ for each state $u$, write
$\mathop{\biguplus}_{(u,w)\in L}wK(u)$ for the concatenation
$w_0K(u_0)\uplus\cdots\uplus w_{m-1}K(u_{m-1})$ in occurrence order.
For $m=0$ the result is $\varnothing$.

\begin{definition}[Bounded execution lists]\label{paths}

For atomic commands, $\mathcal P_N(\mathsf{skip},s)=[(s,1)]$ and
$\mathcal P_N(X\leftarrow E,s)=[(s[X\mapsto\sem E s],1)]$.
For $r=\{a_i:k_i\}_{i=1}^{m}$, the list
$\mathcal P_N(X\xleftarrow{\$}r,s)$ contains the entries
$(s[X\mapsto k_i],a_i)$ in order of increasing $i$.
A conditional selects $\mathcal P_N(C,s)$ if $[B](s)=1$ and
$\mathcal P_N(D,s)$ otherwise. For a sequence, put
$
 \mathcal P_N(C;D,s)=
 \mathop{\biguplus}_{(u,w)\in\mathcal P_N(C,s)} w\mathcal P_N(D,u).
$
For $W=\wh B C$, let $j$ count the iterations still available to the
current invocation.   Put $\mathcal P_N(W,s)=L_{N,N}(s)$, where
\[
 L_{N,j}(s)=
 \begin{cases}
 [(s,1)] & \text{if }[B](s)=0,\\
 \varnothing & \text{if }[B](s)=1\text{ and }j=0,\\
 \displaystyle\mathop{\biguplus}_{(u,w)\in\mathcal P_N(C,s)}
 wL_{N,j-1}(u) & \text{if }[B](s)=1\text{ and }j>0.
 \end{cases}
\]

\end{definition}

\begin{example}
For the loop $W$ of the running example of Section~\ref{sec:sem}, starting from $s_1$,
$\mathcal P_0(W,s_1)$ is empty.
More generally, for every $N\geq1$,
$
    \mathcal P_N(W,s_1)
    =
    [(s_0,2^{-1}),\ldots,(s_0,2^{-N})].
$
Although all these executions terminate in the
same state $s_0$, they correspond to different
numbers of loop iterations and therefore appear
as separate entries.
For every bounded nonnegative expectation $f$,
we obtain
$\sum_{(u,w)\in\mathcal P_N(W,s_1)}wf(u)=\sum_{j=1}^N2^{-j}f(s_0)$.
This sum equals $(1-2^{-N})f(s_0)$ and increases to
$f(s_0)=\W_W(f)(s_1)$.

\end{example}

\subsubsection{Convergence of the finite approximations}
The following lemma establishes two properties
of bounded execution lists that are essential
to our arithmetic representation of weakest
preexpectations.
First, the lists can be computed uniformly in
the iteration bound and the initial state.
This allows us to represent all bounded execution
lists of a given command by a single arithmetic
formula.
Second, for every bounded nonnegative expectation,
the weighted sums over these lists converge
monotonically to the weakest preexpectation.
This allows us to characterize strict rational
lower bounds on weakest preexpectations using
finite witnesses.

\begin{lemma}[Exhaustion by finite executions]
\label{exhaust}
For every command $C$, the following hold.
\begin{enumerate}
\item The function mapping $(N,s)$ to the code
of the bounded execution list $\mathcal P_N(C,s)$
is total and computable.

\item For every state $s\in\St$ and every bounded
nonnegative expectation $f$,
\[
 \sum_{(u,w)\in\mathcal P_N(C,s)}wf(u)
 \ \uparrow\ \W_C(f)(s)
 \qquad\text{as }N\to\infty.
\]
\end{enumerate}
\end{lemma}

 \begin{proof}
\emph{Proof of (1).}
We proceed by structural induction on the command
$C$.

For $\mathsf{skip}$ and deterministic assignments,
the bounded execution list consists of a single
entry, which is computable because arithmetic
expressions are total and computable.
For a probabilistic assignment, the sampling
distribution has finite support and rational
probabilities. Hence the list can be computed
by enumerating the finitely many sampling outcomes.

For a conditional, we evaluate the guard at the
initial state and then compute the bounded
execution list of the selected branch using
the induction hypothesis.

For a sequential composition $C;D$, we first
compute $\mathcal P_N(C,s)$.
For each entry $(u,w)$ of this finite list,
we compute $\mathcal P_N(D,u)$ using the
induction hypothesis and multiply each of its
weights by $w$.
Concatenating the resulting finite lists yields
$\mathcal P_N(C;D,s)$.
Since both component computations terminate
and the first list is finite, the entire
computation terminates.

For a loop $W=\wh B C$, the structural induction
hypothesis ensures that $\mathcal P_N(C,u)$
is computable uniformly in $N$ and $u$.
We use a subsidiary induction on $j$ to establish
the computability of $L_{N,j}(s)$.

If $j=0$, evaluating the guard determines whether
the result is $[(s,1)]$ or $\varnothing$.
Suppose that $j>0$.
If the guard is false, the result is $[(s,1)]$.
Otherwise, we first compute the finite list
$\mathcal P_N(C,s)$.
For each entry $(u,w)$ of this list, we compute
$L_{N,j-1}(u)$ by the subsidiary induction
hypothesis, multiply its weights by $w$, and
concatenate the resulting lists.
Every recursive call decreases the remaining
iteration bound $j$, and each stage involves
only finitely many such calls.
Hence the computation terminates for every
$N,j\in\N$ and every $s\in\St$.

Taking $j=N$, we conclude that
$\mathcal P_N(W,s)=L_{N,N}(s)$ is computable
uniformly in $N$ and $s$.

Since states, rational numbers and finite lists
admit effective encodings, all the operations
used in the above construction, including
weight multiplication and list concatenation,
can be performed effectively on their codes.
Thus the function mapping $(N,s)$ to the code
of $\mathcal P_N(C,s)$ is total and computable.
This proves~(1).

\smallskip
\noindent
\emph{Proof of (2).}
For every command $C$, state $s\in\St$, bound
$N\in\N$ and bounded nonnegative expectation $f$,
write
$S_N(C,s,f)= \sum_{(u,w)\in\mathcal P_N(C,s)}wf(u)$.
We establish the desired convergence in three
steps. First, we characterize the terminating
executions represented by $\mathcal P_N(C,s)$.
Second, we show that $S_N(C,s,f)$ increases to
the weighted sum over all terminating executions
of $C$ from $s$.
Finally, we show that this sum coincides with
$\W_C(f)(s)$.

\smallskip
\noindent
\emph{Step 1. Characterization of bounded executions.}
We call a terminating execution of $C$ from $s$
\emph{$N$-bounded} if every invocation of a loop
during the execution performs at most $N$
iterations.
The weight of an execution is the product of
the probabilities of all sampling outcomes
along that execution, with the empty product
equal to $1$.

We claim that the occurrences in
$\mathcal P_N(C,s)$ are in one-to-one
correspondence with the $N$-bounded terminating
executions of $C$ from $s$.
Under this correspondence, each occurrence
$(u,w)$ records the final state $u$ and the
weight $w$ of the corresponding execution.
We distinguish different occurrences of the
same entry because distinct executions may have
both the same final state and the same weight.

We prove this claim by structural induction on $C$.
The atomic cases follow directly from
Definition~\ref{paths}.
For a conditional, the guard uniquely determines
the branch to be executed, so the claim follows
from the induction hypothesis for the selected
branch.

For a sequential composition $C;D$, every
terminating execution decomposes uniquely into
a terminating execution of $C$ from $s$ to some
intermediate state $u$, followed by a terminating
execution of $D$ from $u$.
The entire execution is $N$-bounded if and only
if both component executions are $N$-bounded.
Moreover, if their respective weights are $w$
and $v$, then the weight of the entire execution
is $wv$.

By the induction hypothesis, the first component
is represented by an occurrence $(u,w)$ in
$\mathcal P_N(C,s)$, and the second component
is represented by an occurrence in
$\mathcal P_N(D,u)$.
The construction of $\mathcal P_N(C;D,s)$
combines every such pair of occurrences and
multiplies their weights.
It therefore represents exactly the $N$-bounded
terminating executions of $C;D$ with their
correct weights.

For a loop $W=\wh B C$, we establish a more
general claim by induction on $j$.
The list $L_{N,j}(s)$ represents precisely the
terminating executions of $W$ from $s$ in which
the current invocation of $W$ performs at most
$j$ iterations and every invocation of a loop
within the body performs at most $N$ iterations.

If the guard is false, the loop terminates
immediately in state $s$ with weight $1$,
regardless of the value of $j$.
This gives the singleton list $[(s,1)]$.

If the guard is true and $j=0$, the loop must
execute its body at least once to terminate,
but no further iteration is permitted.
Hence there is no terminating execution satisfying
the prescribed bound, and the corresponding
list is empty.

Finally, suppose that the guard is true and
$j>0$.
Every terminating execution satisfying the
prescribed bounds consists of an $N$-bounded
terminating execution of the body $C$, followed
by an execution of $W$ performing at most
$j-1$ further iterations of the current invocation.
By the structural induction hypothesis, the
first part is represented by $\mathcal P_N(C,s)$.
By the subsidiary induction hypothesis, the
second part is represented by $L_{N,j-1}(u)$,
where $u$ is the intermediate state.
The third clause in the definition of $L_{N,j}(s)$
combines exactly these executions and multiplies
their weights.

Taking $j=N$ establishes the claim for
$\mathcal P_N(W,s)$ and completes the structural
induction.

\smallskip
\noindent
\emph{Step 2. Monotonicity and exhaustion.}
Let $\mathcal E_N(C,s)$ denote the set of
$N$-bounded terminating executions of $C$ from
$s$, and let $\mathcal E(C,s)$ denote the set
of all terminating executions of $C$ from $s$.
For every execution $\pi$, write $u_\pi$ and
$w_\pi$ for its final state and weight,
respectively.
By Step~1, we have
$S_N(C,s,f)= \sum_{\pi\in\mathcal E_N(C,s)} w_\pi f(u_\pi)$.

Every $N$-bounded terminating execution is also
$(N+1)$-bounded.
Moreover, increasing the bound changes neither
the final state nor the weight of an execution
already admitted at the previous bound.
Hence $\mathcal E_N(C,s)\subseteq
\mathcal E_{N+1}(C,s)$.
Since $f$ is nonnegative and all execution
weights are positive, it follows that
$S_N(C,s,f)\leq S_{N+1}(C,s,f)$.

We next show that every terminating execution
is included at some finite bound.
Let $\pi\in\mathcal E(C,s)$.
Since $\pi$ terminates, it contains only finitely
many loop invocations, each of which performs
finitely many iterations.
Let $N_\pi$ be the maximum of these iteration
counts, taking $N_\pi=0$ if no loop is invoked.
Then $\pi\in\mathcal E_N(C,s)$ for every
$N\geq N_\pi$.
Consequently,
$\mathcal E(C,s)=\bigcup_{N\in\N}
\mathcal E_N(C,s)$.

We now claim that
$\sup_{N\in\N}S_N(C,s,f) = \sum_{\pi\in\mathcal E(C,s)} w_\pi f(u_\pi)$.
Since $\mathcal E_N(C,s)\subseteq\mathcal E(C,s)$
and all summands are nonnegative, the left-hand
side is at most the right-hand side.

For the converse inequality, let $F$ be any
nonempty finite subset of $\mathcal E(C,s)$.
Taking $N=\max_{\pi\in F}N_\pi$, we have
$F\subseteq\mathcal E_N(C,s)$ and therefore
$\sum_{\pi\in F}w_\pi f(u_\pi) \leq S_N(C,s,f) \leq\sup_{N\in\N}S_N(C,s,f)$.
The same inequality holds trivially for the
empty set.
Since a sum of nonnegative terms is the supremum
of its finite subsums, taking the supremum over
all finite subsets $F$ establishes the converse
inequality.

Together with monotonicity, this proves that
$S_N(C,s,f)$ increases to the weighted sum over
all terminating executions of $C$ from $s$.

\smallskip
\noindent
\emph{Step 3. Identification with the weakest
preexpectation.}
Write
$S(C,s,f)= \sum_{\pi\in\mathcal E(C,s)} w_\pi f(u_\pi)$.
We show by structural induction on $C$ that
$S(C,s,f)=\W_C(f)(s)$ for every state $s$
and every bounded nonnegative expectation $f$.

For $\mathsf{skip}$, there is exactly one
terminating execution, with final state $s$
and weight $1$.
Hence $S(\mathsf{skip},s,f)=f(s)
=\W_{\mathsf{skip}}(f)(s)$.

Similarly, for a deterministic assignment
$X\leftarrow E$, the unique execution yields
the final state $s[X\mapsto\sem E s]$ with
weight $1$.
Thus $S(X\leftarrow E,s,f)
=f(s[X\mapsto\sem E s])
=\W_{X\leftarrow E}(f)(s)$.

For a probabilistic assignment
$X\xleftarrow{\$}r$, where
$r=\{a_i:k_i\}_{i=1}^{m}$,
there is one execution for each sampling outcome
$k_i$, with weight $a_i$.
Consequently,
$S(X\xleftarrow{\$}r,s,f)
=\sum_{i=1}^{m}a_i f(s[X\mapsto k_i])
=\W_{X\xleftarrow{\$}r}(f)(s)$.

For a conditional, all executions follow the
branch selected by the guard at $s$.
The desired equality therefore follows directly
from the induction hypothesis for that branch.

For a sequential composition $C;D$, we group
the terminating executions according to their
initial execution of $C$.
For each terminating execution $\pi$ of $C$,
the sum of the contributions of all its
terminating continuations is
$w_\pi S(D,u_\pi,f)$.
By the induction hypothesis for $D$, this is
equal to $w_\pi\W_D(f)(u_\pi)$.
Since all summands are nonnegative, we may
regroup the sum to obtain
\begin{align*}
 S(C;D,s,f)
 &=\sum_{\pi\in\mathcal E(C,s)}
   w_\pi S(D,u_\pi,f) =\sum_{\pi\in\mathcal E(C,s)}
   w_\pi\W_D(f)(u_\pi) =S(C,s,\W_D(f))\\
 &=\W_C(\W_D(f))(s) =\W_{C;D}(f)(s).
\end{align*}
The penultimate equality follows from the
induction hypothesis for $C$, which is applicable
because $\W_D(f)$ is bounded and nonnegative.
The last equality follows from
Lemma~\ref{exit}.

Finally, consider a loop $W=\wh B C$.
For every $j\in\N$, let $A_j(s)$ denote the
weighted sum of the values of $f$ over all
terminating executions of $W$ from $s$ in which
the current invocation of $W$ performs exactly
$j$ iterations.
There is no restriction on the number of
iterations performed by loops within $C$.

We claim that $A_j=T_{B,C}^{j}([\neg B]f)$
for every $j\in\N$.
We prove this claim by induction on $j$.

For $j=0$, the loop terminates without executing
its body if and only if the guard is false
at the initial state.
In this case, the final state is $s$ and the
execution has weight $1$.
Therefore, $A_0(s)=[\neg B](s)f(s)$,
which gives $A_0=T_{B,C}^{0}([\neg B]f)$.

Suppose that $A_j=T_{B,C}^{j}([\neg B]f)$.
An execution performing exactly $j+1$ iterations
must first satisfy the guard, execute the body
$C$ once, and then perform exactly $j$ further
iterations.
Grouping these executions according to their
first execution of $C$, we obtain
\begin{align*}
 A_{j+1}(s)
 &=[B](s)
   \sum_{\pi\in\mathcal E(C,s)}
   w_\pi A_j(u_\pi) =[B](s)\W_C(A_j)(s) =T_{B,C}(A_j)(s) =T_{B,C}^{j+1}([\neg B]f)(s).
\end{align*}
The second equality follows from the structural
induction hypothesis for $C$, which is applicable
because $A_j=T_{B,C}^{j}([\neg B]f)$ is bounded
and nonnegative.
The third equality follows from the definition
of $T_{B,C}$, and the last equality follows from
the induction hypothesis on $j$.
This proves the claim.

Every terminating execution of $W$ performs
a unique finite number of iterations of the
current loop invocation.
We may therefore partition all terminating
executions according to this number.
Since all contributions are nonnegative,
regrouping the sum is legitimate.
By Lemma~\ref{exit}, we obtain
\[
 S(W,s,f)
 =\sum_{j\geq0}A_j(s)
 =\sum_{j\geq0}T_{B,C}^{j}([\neg B]f)(s)
 =\W_W(f)(s).
\]
This completes the structural induction.

Combining Steps~2 and~3, we conclude that
$
 \sum_{(u,w)\in\mathcal P_N(C,s)}wf(u)
 =S_N(C,s,f)
 \ \uparrow\ S(C,s,f)
 =\W_C(f)(s).
$
This proves~(2) and completes the proof.
\end{proof}

\subsubsection{Uniform representations of preexpectations and loop iterates}
Batz et al.~\cite[Theorems~8.4 and~10.2]{BatzEtAl2021} establish a
Dedekind normal form and expressiveness for their expectation language.
Our loop rule will require a single finite derivation covering all
iteration counts. A separate formula for each fixed count would not
suffice. We therefore represent the guarded iterates by one cut formula
in integer arithmetic, keeping the iteration count as a free variable.
The construction also handles bounded signed expectations.

\begin{theorem}[Uniform arithmetic expressiveness]\label{cuts}
Fix a command $C$, a guard $B$, and a parameter context $(\zz,\Delta)$.
Given an arithmetic representation of a
bounded expectation $f$ on $\St\times D_\Delta$, one can effectively
construct representations of both of the following:
\begin{enumerate}
\item $\W_C(f)$ in the original context $(\zz,\Delta)$,
\item the family $(T_{B,C}^n(f))_{n\in\N}$ in the extended context
$((\zz,\nv),\Delta(\zz)\land\nv\ge0)$, where $\nv$ is fresh.
\end{enumerate}
The second representation uses one cut formula
$L(\ssv,\zz,\nv,p,q)$ for all admissible parameter values and all
iteration counts, with rational bounds independent of both.
\end{theorem}

 \begin{proof}
Let $(l,b,L_f)$ be an arithmetic representation
of $f$ in the parameter context $(\zz,\Delta)$.
We first consider the case where $f$ is nonnegative.
In Steps~1 and~2, we construct an arithmetic
representation of $\W_C(f)$.
In Step~3, we extend this construction to obtain
a uniform arithmetic representation of the family
$(T_{B,C}^n(f))_{n\in\N}$.
Finally, in Step~4, we extend both constructions
to bounded signed expectations.

\smallskip
\noindent
\emph{Step 1. Finite witnesses for strict lower bounds.}
Suppose that $0\leq f\leq b$.
Fix an initial state $s\in\St$, an admissible
valuation $\eta$ of the logical parameters
$\zz$, and a rational number $r$.

By Lemma~\ref{exhaust}(2), we have
$\W_C(f)(s,\eta) = \sup_{N\in\N} \sum_{(u,w)\in\mathcal P_N(C,s)} wf(u,\eta)$.
Consequently, $r<\W_C(f)(s,\eta)$ holds if and
only if there exists some $N\in\N$ such that
the weighted sum over $\mathcal P_N(C,s)$
is strictly greater than $r$.
Although this sum contains only finitely many
terms, the values $f(u,\eta)$ need not be
rational.
We therefore replace each of these values by
a sufficiently close rational lower approximation.
More precisely, write
$\mathcal P_N(C,s)=[(u_i,w_i)]_{0\leq i<m}$.
We claim that
\begin{equation}\label{listcut}
\begin{aligned}
 &r<\W_C(f)(s,\eta) \ \Longleftrightarrow
 \exists N\in\N\
 \exists(q_i)_{i<m}\in\Q^m\,
 \left(
   \forall i<m\,
   (q_i<f(u_i,\eta))
   \land
   r<\sum_{i<m}w_iq_i
 \right),
\end{aligned}
\end{equation}
where $m$ and the entries $(u_i,w_i)$ on the
right-hand side are determined by $N$ and $s$.

Suppose first that $r<\W_C(f)(s,\eta)$.
By Lemma~\ref{exhaust}(2), there exists
$N\in\N$ such that
$S=\sum_{i<m}w_if(u_i,\eta)>r$.
Choose a real number $\varepsilon$ satisfying
$0<\varepsilon<S-r$.
By the density of $\Q$ in $\R$, for every
$i<m$ there exists a rational number $q_i$
such that
$f(u_i,\eta)-\varepsilon<q_i<f(u_i,\eta)$.
Moreover, applying Lemma~\ref{exhaust}(2)
to the constant expectation $1$, we obtain
$\sum_{i<m}w_i\leq\W_C(1)(s)\leq1$,
where the last inequality follows from the
fact that the semantics of $C$ is a
subdistribution.
It follows that
$
 \sum_{i<m}w_iq_i
 \geq
 \sum_{i<m}w_i(f(u_i,\eta)-\varepsilon)  =S-\varepsilon\sum_{i<m}w_i \geq S-\varepsilon >r.
$
Thus the chosen bound $N$ and the rational
numbers $q_i$ satisfy the right-hand side
of~\eqref{listcut}.

Conversely, suppose that there exist a bound
$N$ and rational numbers $q_i$ satisfying
the right-hand side of~\eqref{listcut}.
Since every weight $w_i$ is positive and
$q_i<f(u_i,\eta)$ for every $i<m$, we have
$r<\sum_{i<m}w_iq_i \leq\sum_{i<m}w_if(u_i,\eta) \leq\W_C(f)(s,\eta)$,
where the last inequality follows from
Lemma~\ref{exhaust}(2).
This establishes~\eqref{listcut}.

The equivalence also covers the case where
$\mathcal P_N(C,s)$ is empty.
In this case, $m=0$, the tuple of rational
witnesses is empty, and the weighted sum is
zero.
Hence an empty list can witness precisely
those thresholds $r$ satisfying $r<0$.

\smallskip
\noindent
\emph{Step 2. Arithmetic representation of
$\W_C(f)$.}
We now show that the right-hand side
of~\eqref{listcut} can be expressed by a
single first-order arithmetic formula.

By Lemma~\ref{exhaust}(1), the function mapping
$(N,s)$ to the code of $\mathcal P_N(C,s)$
is total and computable.
By Lemma~\ref{coding}, its graph admits an
effectively constructible arithmetic formula
$\mathrm{List}_C(\ssv,N,w)$.
More precisely, for every $N\in\N$ and
$s\in\St$, the formula
$\mathrm{List}_C(s(\bar X),N,w)$ holds if and
only if $w$ is the code of $\mathcal P_N(C,s)$.

Let $m$ denote the length of the list encoded
by $w$, and let $(u_i,w_i)$ denote its
$i$-th entry, for $0\leq i<m$.
Since the length and entries of a coded finite
list can be computed effectively, they can
also be accessed by arithmetic formulas using
Lemma~\ref{coding}.

We next explain how to express the existence
of the rational witnesses in~\eqref{listcut}.
The number $m$ of witnesses depends on the
initial state and the iteration bound.
Consequently, we cannot introduce a fixed
tuple of $m$ logical variables in the formula.
Instead, we encode the entire finite sequence
$(q_i)_{i<m}$ by a single integer $a$.
Each rational number $q_i$ is represented by
a pair of integers $(p_i,d_i)$ with $d_i>0$,
so that $q_i=p_i/d_i$.

For each $i<m$, the comparison
$q_i<f(u_i,\eta)$ can be expressed using
the given cut formula for $f$.
Indeed, by Definition~\ref{cutdef}, it is
equivalent to
$L_f(u_i(\bar X),\zz,p_i,d_i)$ under the
valuation $\eta$.
The requirement that all rational witnesses
are strict lower approximations can therefore
be expressed by the bounded universal formula
$\forall i<m\, L_f(u_i(\bar X),\zz,p_i,d_i)$,
where the state coordinates of $u_i$ and the
integers $p_i,d_i$ are obtained from the
sequence codes $w$ and $a$, respectively.

It remains to express the inequality
$r<\sum_{i<m}w_iq_i$.
Since all the weights $w_i$ and witnesses
$q_i$ are rational, their weighted sum is
also rational.
It can be computed by successively forming
the partial sums
$c_0=0$ and $c_{i+1}=c_i+w_iq_i$ for $i<m$.
Thus $c_m=\sum_{i<m}w_iq_i$.

The sequence $(c_i)_{0\leq i\leq m}$ can
be encoded by a single integer, and its
defining equations can be expressed in
first-order integer arithmetic.
For $r=p/q$ with $q>0$, the comparison
$r<c_m$ is then expressed by cross
multiplication.
Equivalently, the entire computation of the
weighted rational sum can be represented
arithmetically by Lemma~\ref{coding}.

Let $\mathrm{Approx}_f(w,a,\zz,p,q)$
abbreviate the conjunction of the arithmetic
conditions asserting that
\begin{enumerate}
\item $a$ encodes a sequence of $m$ rational
numbers, where $m$ is the length of the list
encoded by $w$,
\item every encoded rational number $q_i$
satisfies $q_i<f(u_i,\eta)$, as expressed by
the corresponding instance of $L_f$, and
\item $p/q<\sum_{i<m}w_iq_i$.
\end{enumerate}
By the preceding construction,
$\mathrm{Approx}_f$ is an effectively
constructible first-order arithmetic formula.

We can now define
\[
\begin{aligned}
 L_{\W_C(f)}(\ssv,\zz,p,q)
 &\equiv \exists N,w,a\,\bigl(N\geq0\land \mathrm{List}_C(\ssv,N,w)\\
 &\hspace{6em}{}\land\mathrm{Approx}_f(w,a,\zz,p,q)\bigr).
\end{aligned}
\]
By~\eqref{listcut}, for every initial state
$s$, every admissible valuation $\eta$ and
every $p,q\in\Z$ with $q>0$, this formula
holds at $\ssv=s(\bar X)$ if and only if
$p/q<\W_C(f)(s,\eta)$.

Notice that the iteration bound $N$ is
existentially quantified inside the cut
formula.
It may therefore depend on the initial state,
the logical parameters and the rational
threshold under consideration.
No common iteration bound for all inputs
or all rational thresholds is required.

Finally, since $0\leq f\leq b$ and the total
mass of every output subdistribution is at
most one, we have $0\leq\W_C(f)\leq b$.
Consequently, $(0,b,L_{\W_C(f)})$ is an
arithmetic representation of $\W_C(f)$ in
the original parameter context $(\zz,\Delta)$.

\smallskip
\noindent
\emph{Step 3. Uniform arithmetic representation
of the iterates.}
We next construct a single arithmetic formula
representing $T_{B,C}^n(f)$ for all $n\in\N$.
Recall that $T_{B,C}(f)=[B]\W_C(f)$.
Thus $T_{B,C}^n(f)$ corresponds to exactly $n$
successive executions of the body $C$, with
the guard $B$ required to hold before each
execution.

We distinguish two natural numbers in this
construction.
The number $n$ specifies how many successive
guarded executions of $C$ are required.
The number $N$ bounds the number of iterations
of every loop invoked within these executions
of $C$.
In particular, $n$ is a parameter of the
expectation to be represented, whereas $N$
is used to obtain finite approximations.

For every $N,n\in\N$ and $s\in\St$, define
a finite list $Q_{N,n}(s)$ recursively by
$Q_{N,0}(s)=[(s,1)]$
and
\[
 Q_{N,n+1}(s)=
 \begin{cases}
 \varnothing,
 &\text{if }[B](s)=0,\\
 \displaystyle
 \mathop{\biguplus}_{(u,w)\in\mathcal P_N(C,s)}
 wQ_{N,n}(u),
 &\text{if }[B](s)=1.
 \end{cases}
\]
The base case represents zero executions of
the body and therefore leaves the initial
state unchanged.
In the inductive case, the guard must hold
before the first execution of $C$.
Each terminating execution of the body is
then followed by exactly $n$ further guarded
executions.

Notice that no guard is imposed after the
last execution of the body.
This agrees with the definition of $T_{B,C}^n(f)$,
since $T_{B,C}^0(f)=f$.

We first show that the function mapping
$(N,n,s)$ to the code of $Q_{N,n}(s)$ is
total and computable.
For $n=0$, it returns the code of the
singleton list $[(s,1)]$.
For $n+1$, it first evaluates the guard.
If the guard is false, it returns the code
of the empty list.
Otherwise, it computes $\mathcal P_N(C,s)$
using Lemma~\ref{exhaust}(1) and recursively
computes $Q_{N,n}(u)$ for each entry $(u,w)$
of this finite list.
All recursive calls decrease the second
argument, and weight multiplication and
list concatenation are computable.
Hence the construction terminates for every
input.

By Lemma~\ref{coding}, there is therefore a
single arithmetic formula
$\mathrm{Iter}_{B,C}(\ssv,N,\nv,w)$
representing the graph of this function.
In particular, assigning $n$ to $\nv$ and
$s(\bar X)$ to $\ssv$ makes this formula
hold precisely when $w$ is the code of
$Q_{N,n}(s)$.

We next establish that, for every fixed
$n\in\N$,
\begin{equation}\label{iterexhaust}
 \sum_{(u,w)\in Q_{N,n}(s)}wf(u,\eta)
 \ \uparrow\
 T_{B,C}^n(f)(s,\eta)
 \qquad\text{as }N\to\infty.
\end{equation}

By induction on $n$, the occurrences in
$Q_{N,n}(s)$ correspond precisely to
terminating executions consisting of exactly
$n$ successive guarded executions of $C$,
in which every invocation of a loop within
$C$ performs at most $N$ iterations.
The base case follows from the definition
of $Q_{N,0}(s)$.
For the inductive step, the construction
combines one bounded execution of $C$ with
$n$ further guarded executions, multiplying
their weights.

Increasing $N$ preserves every execution
already represented, together with its final
state and weight.
Moreover, every terminating sequence of $n$
guarded executions contains only finitely many
loop invocations, each performing finitely many
iterations.
It is therefore represented in $Q_{N,n}(s)$
for some sufficiently large $N$.
By the same argument as in
Lemma~\ref{exhaust}(2), the weighted sums
increase to the sum over all terminating
sequences of exactly $n$ guarded executions.

Let $A_n(s,\eta)$ denote this latter sum.
We show by induction on $n$ that
$A_n=T_{B,C}^n(f)$.

For $n=0$, no command is executed, so
$A_0=f=T_{B,C}^0(f)$.
Suppose that $A_n=T_{B,C}^n(f)$.
A sequence of $n+1$ guarded executions
requires the initial guard to hold, followed
by one terminating execution of $C$ and
then $n$ further guarded executions.
Grouping these sequences according to the
output state of the first execution of $C$,
we obtain
\begin{align*}
 A_{n+1}(s,\eta)
 &=[B](s)\sum_{u\in\St}
   (\sem C s)(u)A_n(u,\eta) =[B](s)\W_C(A_n)(s,\eta)\\
 &=T_{B,C}(A_n)(s,\eta) =T_{B,C}^{n+1}(f)(s,\eta).
\end{align*}
This proves the claim and
establishes~\eqref{iterexhaust}.

Since $0\leq f\leq b$ and $T_{B,C}$ preserves
the interval $[0,b]$, induction on $n$ gives
$0\leq T_{B,C}^n(f)\leq b$ for every $n\in\N$.
Applying~\eqref{iterexhaust} to the constant
expectation $1$ also shows that the total
weight of every list $Q_{N,n}(s)$ is at
most one.

We can therefore repeat the finite-witness
argument of Step~1 and the arithmetic
construction of Step~2.
The only change is that the predicate
$\mathrm{List}_C$ is replaced by
$\mathrm{Iter}_{B,C}$.
More precisely, define
\[
\begin{aligned}
 L(\ssv,\zz,\nv,p,q)
 \equiv \exists N,w,a\,\bigl(
 &N\geq0
 \land \mathrm{Iter}_{B,C}(\ssv,N,\nv,w) \land
 \mathrm{Approx}_f(w,a,\zz,p,q)
 \bigr).
\end{aligned}
\]
For every $n\in\N$, every initial state $s$,
every admissible valuation $\eta$ and every
$p,q\in\Z$ with $q>0$, this formula holds
at $\ssv=s(\bar X)$ and $\nv=n$ if and only
if $p/q<T_{B,C}^n(f)(s,\eta)$.

Crucially, the variable $\nv$ remains free
in $L$, whereas the approximation bound $N$
is existentially quantified.
Thus the same cut formula represents every
member of the family $(T_{B,C}^n(f))_{n\in\N}$.
Furthermore, the rational bounds $0$ and $b$
are independent of both $n$ and the values
of the logical parameters.

Consequently, $(0,b,L)$ is an arithmetic
representation of the entire family in the
extended parameter context
$((\zz,\nv),\Delta(\zz)\land\nv\geq0)$.

\smallskip
\noindent
\emph{Step 4. Extension to bounded signed
expectations.}
We now remove the assumption that $f$ is
nonnegative.
Suppose that $l\leq f\leq b$, where $l$ and
$b$ are rational numbers.
Define the positive and negative parts of
$f$ by $f^+=\max\{f,0\}$ and
$f^-=\max\{-f,0\}$, respectively.
Then $f=f^+-f^-$, with
$0\leq f^+\leq\max\{b,0\}$ and
$0\leq f^-\leq\max\{-l,0\}$.

By Lemma~\ref{arithops}, arithmetic
representations of $f^+$ and $f^-$ can be
effectively constructed from the given
representation of $f$.
Since both expectations are nonnegative,
Steps~1 and~2 yield arithmetic representations
of $\W_C(f^+)$ and $\W_C(f^-)$.
Similarly, Step~3 yields uniform arithmetic
representations of the families
$(T_{B,C}^n(f^+))_{n\in\N}$ and
$(T_{B,C}^n(f^-))_{n\in\N}$.

By linearity of the weakest preexpectation
transformer, we have
$\W_C(f)=\W_C(f^+)-\W_C(f^-)$.
Moreover, since $T_{B,C}$ is linear, all its
iterates are linear.
Hence, for every $n\in\N$,
$T_{B,C}^n(f)=T_{B,C}^n(f^+)-T_{B,C}^n(f^-)$.
Applying the subtraction construction of
Lemma~\ref{arithops} to the corresponding
representations yields arithmetic representations
of both $\W_C(f)$ and the entire family
$(T_{B,C}^n(f))_{n\in\N}$.

It remains to establish uniform rational bounds.
By the bounds obtained for the nonnegative
parts, we have
$0\leq\W_C(f^+)\leq\max\{b,0\}$ and
$0\leq\W_C(f^-)\leq\max\{-l,0\}$.
Consequently,
$\min\{l,0\}\leq\W_C(f)\leq\max\{b,0\}$.
The same argument gives
$\min\{l,0\}\leq T_{B,C}^n(f)\leq\max\{b,0\}$
for every $n\in\N$.
These bounds are independent of the iteration
count and the values of the logical parameters.

The inclusion of zero in the output interval
is necessary in general, since the total mass
of an output subdistribution may be strictly
less than one.

All the constructions above are effective
and use only first-order integer arithmetic.
The first construction preserves the original
parameter context, while the second introduces
only the additional free parameter $\nv$.
This establishes both claims of the theorem.
\end{proof}

\subsection{Exact loop invariants}
We now know that the weakest preexpectation can be expressed in
arithmetic. To prove a proposed expression correct, can we simply
check that it satisfies the loop equation?

\begin{example}[Why the invariant equation is insufficient]\label{why}
Consider $\Omega=\wh{\top}{\mathsf{skip}}$ and $f=1$.
The equation $I=[\neg B]f+T_{B,C}(I)$ reduces to $I=I$.
Thus $I=1$ satisfies the equation, although $\W_\Omega(1)=0$
because no execution exits. After any number of iterations the
entire proposed value $1$ is still assigned to continuing executions.
\end{example}

For a general loop, $T_{B,C}^n(I)$ is the contribution of $I$ after
$n$ guarded executions of the body. An exact invariant must eventually
account for its entire value through exits. To prove that the
residual tends to zero, it suffices to find upper bounds that become
arbitrarily small at each input. These bounds need not themselves
decrease. Fix the logical parameters in the following lemma.

\begin{lemma}[Exactness of loop invariants]\label{residual}
Let $W=\wh B C$, let $f,I$ be bounded nonnegative expectations,
and put $e=[\neg B]f$. The following conditions are equivalent.
\begin{enumerate}
\item $I=\W_W(f)$.
\item $I=e+T_{B,C}(I)$ and $T_{B,C}^n(I)\to0$ pointwise.
\item $I=e+T_{B,C}(I)$ and there is a uniformly bounded family of
nonnegative expectations $(U_n)_{n\in\N}$ such that $I\le U_0$,
$T_{B,C}(U_n)\le U_{n+1}$ for every $n$, and $\inf_n U_n(s)=0$
for every state $s$.
\end{enumerate}
\end{lemma}

\begin{proof}
Recall that $T_{B,C}(f)=[B]\W_C(f)$.
Since the weakest preexpectation transformer
$\W_C$ is linear and monotone, so is $T_{B,C}$.
In particular, $T_{B,C}$ preserves nonnegativity,
and every iterate $T_{B,C}^n$ is also linear and
monotone.
We prove the equivalence by establishing
$(1)\Rightarrow(2)$, $(2)\Rightarrow(3)$,
and $(3)\Rightarrow(1)$.

\smallskip
\noindent
\emph{$(1)\Rightarrow(2)$.}
Suppose that $I=\W_W(f)$.
By Lemma~\ref{exit} and the definition
$e=[\neg B]f$, we have
$I=\sum_{j\geq0}T_{B,C}^j(e)$.
Since $e$ is nonnegative and $T_{B,C}$ preserves
nonnegativity, every term in this series is
nonnegative.
Moreover, since $I$ is bounded, the series
converges to a finite value at every state.

We first show that $I$ satisfies the invariant
equation $I=e+T_{B,C}(I)$.
Since the partial sums of the series increase
pointwise to $I$, the monotone convergence
theorem allows us to interchange $T_{B,C}$ with
the infinite sum.
More explicitly, for every state $s$, we have
\begin{align*}
 T_{B,C}(I)(s)
 &=[B](s)\sum_{u\in\St}
   (\sem C s)(u)I(u) =[B](s)\sum_{u\in\St}
   (\sem C s)(u)
   \sum_{j\geq0}T_{B,C}^j(e)(u)\\
 &=\sum_{j\geq0}[B](s)
   \sum_{u\in\St}
   (\sem C s)(u)T_{B,C}^j(e)(u) =\sum_{j\geq0}T_{B,C}^{j+1}(e)(s) =\sum_{j\geq1}T_{B,C}^j(e)(s).
\end{align*}
The interchange of the two sums is justified
by the nonnegativity of all summands.
Since $T_{B,C}^0(e)=e$, separating the first
term of the exit series yields
$I=e+T_{B,C}(I)$.

We next show that, for every $n\in\N$,
$T_{B,C}^n(I)=\sum_{j\geq n}T_{B,C}^j(e)$.
We proceed by induction on $n$.
For $n=0$, the equality follows immediately
from $T_{B,C}^0(I)=I$ and the exit series
representation of $I$.

Suppose that the equality holds for some
$n\in\N$.
Applying $T_{B,C}$ to both sides and using the
same monotone convergence argument as above,
we obtain
\begin{align*}
 T_{B,C}^{n+1}(I)
 &=T_{B,C}\left(\sum_{j\geq n}T_{B,C}^j(e)\right) =\sum_{j\geq n}T_{B,C}^{j+1}(e) =\sum_{j\geq n+1}T_{B,C}^j(e).
\end{align*}
This completes the induction.

Consequently, for every state $s$,
$T_{B,C}^n(I)(s)$ is precisely the tail of the
convergent series $\sum_{j\geq0}T_{B,C}^j(e)(s)$
starting at index $n$.
Since the tails of a convergent series tend
to zero, we obtain
$\lim_{n\to\infty}T_{B,C}^n(I)(s)=0$.
As $s$ was arbitrary, $T_{B,C}^n(I)\to0$
pointwise.
This proves~(2).

\smallskip
\noindent
\emph{$(2)\Rightarrow(3)$.}
Suppose that $I=e+T_{B,C}(I)$ and that
$T_{B,C}^n(I)\to0$ pointwise.
For every $n\in\N$, define
$U_n=T_{B,C}^n(I)$.
We verify that this family satisfies all the
requirements of~(3).

First, since $I$ is nonnegative and $T_{B,C}$
preserves nonnegativity, every $U_n$ is
nonnegative.
Moreover, $U_0=T_{B,C}^0(I)=I$, so $I\leq U_0$.
Second, by the definition of $U_n$, we have
$T_{B,C}(U_n)=T_{B,C}^{n+1}(I)=U_{n+1}$ for every
$n\in\N$.
In particular, $T_{B,C}(U_n)\leq U_{n+1}$.
Third, we show that the family $(U_n)_{n\in\N}$
is uniformly bounded.
Since $e\geq0$, the invariant equation
$I=e+T_{B,C}(I)$ implies $T_{B,C}(I)\leq I$.
Applying the monotone operator $T_{B,C}^n$ to
both sides gives
$U_{n+1} =T_{B,C}^n(T_{B,C}(I)) \leq T_{B,C}^n(I) =U_n$.
Thus $0\leq U_n\leq U_0=I$ for every
$n\in\N$.
Since $I$ is bounded, there exists a constant
$M\geq0$ such that $I(s)\leq M$ for every
state $s$.
It follows that $0\leq U_n(s)\leq M$ for
all $n\in\N$ and all states $s$.
Finally, by the assumed pointwise convergence
of $T_{B,C}^n(I)$ to zero, we have
$\lim_{n\to\infty}U_n(s)=0$ for every state
$s$.
Since every $U_n$ is nonnegative, this implies
$\inf_{n\in\N}U_n(s)=0$.
Hence all the requirements of~(3) are satisfied.

\smallskip
\noindent
\emph{$(3)\Rightarrow(1)$.}
Suppose that $I=e+T_{B,C}(I)$ and that there
exists a uniformly bounded family of
nonnegative expectations $(U_n)_{n\in\N}$
such that $I\leq U_0$,
$T_{B,C}(U_n)\leq U_{n+1}$ for every $n\in\N$,
and $\inf_{n\in\N}U_n(s)=0$ for every
state $s$.

We first show that repeated application of
the invariant equation yields
\begin{equation}\label{eq:residual-expansion}
 I=\sum_{j=0}^{n-1}T_{B,C}^j(e)+T_{B,C}^n(I)
 \qquad\text{for every }n\in\N.
\end{equation}
We proceed by induction on $n$.
For $n=0$, the sum is empty and $T_{B,C}^0(I)=I$,
so the equality holds.

Suppose that~\eqref{eq:residual-expansion}
holds for some $n\in\N$.
By the invariant equation and the linearity
of $T_{B,C}^n$, we have
$T_{B,C}^n(I) =T_{B,C}^n(e+T_{B,C}(I)) =T_{B,C}^n(e)+T_{B,C}^{n+1}(I)$.
Substituting this equality into the induction
hypothesis gives
\begin{align*}
 I
 =\sum_{j=0}^{n-1}T_{B,C}^j(e)+T_{B,C}^n(I) =\sum_{j=0}^{n-1}T_{B,C}^j(e)
   +T_{B,C}^n(e)+T_{B,C}^{n+1}(I) =\sum_{j=0}^{n}T_{B,C}^j(e)+T_{B,C}^{n+1}(I).
\end{align*}
This completes the induction.

Equation~\eqref{eq:residual-expansion} shows
that $T_{B,C}^n(I)$ is exactly the difference
between $I$ and the first $n$ terms of the
exit series.
It therefore remains to show that this
residual converges pointwise to zero.

We first establish that $0\leq T_{B,C}^n(I)\leq U_n$
for every $n\in\N$.
The lower bound follows from the nonnegativity
of $I$ and the fact that $T_{B,C}$ preserves
nonnegativity.
For the upper bound, we proceed by induction
on $n$.
The base case is $T_{B,C}^0(I)=I\leq U_0$.
Suppose that $T_{B,C}^n(I)\leq U_n$.
By the monotonicity of $T_{B,C}$ and the assumed
inequality $T_{B,C}(U_n)\leq U_{n+1}$, we obtain
$T_{B,C}^{n+1}(I) =T_{B,C}(T_{B,C}^n(I)) \leq T_{B,C}(U_n) \leq U_{n+1}$.
Thus the upper bound holds for every $n\in\N$.

We next show that the residuals form a
pointwise decreasing sequence.
Since $e\geq0$, the invariant equation implies
$T_{B,C}(I)\leq I$.
Applying the monotone operator $T_{B,C}^n$ to
both sides yields
$T_{B,C}^{n+1}(I)\leq T_{B,C}^n(I)$ for every
$n\in\N$.

Fix an arbitrary state $s$.
The sequence $(T_{B,C}^n(I)(s))_{n\in\N}$ is
decreasing and bounded below by zero.
It therefore converges to its infimum.
Moreover, the inequality
$0\leq T_{B,C}^n(I)(s)\leq U_n(s)$ implies
$0\leq \inf_{n\in\N}T_{B,C}^n(I)(s) \leq \inf_{n\in\N}U_n(s) =0$.
Consequently,
$\lim_{n\to\infty}T_{B,C}^n(I)(s)=0$.

Notice that this argument does not require
the sequence $(U_n(s))_{n\in\N}$ to be
decreasing or even convergent.
The monotonicity of the residuals, together
with the existence of arbitrarily small
upper bounds, suffices to establish their
convergence to zero.

Finally, evaluating
\eqref{eq:residual-expansion} at $s$ and
taking the limit as $n\to\infty$, we obtain
\begin{align*}
 I(s)
 &=\lim_{n\to\infty}
   \left(
    \sum_{j=0}^{n-1}T_{B,C}^j(e)(s)
    +T_{B,C}^n(I)(s)
   \right) =\sum_{j\geq0}T_{B,C}^j(e)(s) =\W_W(f)(s),
\end{align*}
where the last equality follows from
Lemma~\ref{exit}.
Since $s$ was arbitrary, we conclude that
$I=\W_W(f)$.
This proves~(1) and completes the proof.
\end{proof}

The familiar upper-bound argument uses $e+T_{B,C}(I)\le I$ to
bound the exit series from above. Here equality identifies the
difference between $I$ and each partial sum with $T_{B,C}^n(I)$.
Condition (3) forces that difference to vanish. It also gives us
a way to certify exactness using a family of bounds that may be
simpler to describe than the residuals themselves.

\subsection{A sound and relatively complete unary calculus}

The preceding sections establish two results that
are essential for the construction of our proof system.
Theorem~\ref{cuts} shows that weakest preexpectations
admit uniform arithmetic representations, while
Lemma~\ref{residual} provides a characterization of
exact loop invariants. We now combine these results
to develop a sound and relatively complete calculus
for reasoning about individual probabilistic programs.

\subsubsection{Arithmetic weakest-preexpectation calculus}
The basic judgment of our calculus has the form
$C:f\Rightarrow g$, where $C$ is a command and $f,g$
are arithmetic expectations. The intended meaning
of this judgment is that $g$ is exactly the weakest
preexpectation of $C$ with respect to $f$, that is,
$g=\W_C(f)$.
A distinctive feature of our calculus is that its
judgments may contain free logical parameters.
This allows a single derivation to establish the
weakest preexpectations of an entire indexed family
of postexpectations.

\paragraph{Arithmetic representations in derivations.}
Every expectation appearing in a derivation is
represented by a finite triple $(l,b,L)$ as in
Definition~\ref{cutdef}. We use the same symbol $f$
for an arithmetic representation and the expectation
it represents whenever the distinction is clear
from the context.
Operations on expectations in inference rules,
such as addition, subtraction, rational scaling,
and substitution, abbreviate the effective
constructions on arithmetic representations
established in Lemma~\ref{arithops}.
We fix a choice of these constructions and rename
bound variables whenever necessary to avoid variable
capture.
Two different arithmetic representations may
denote the same expectation. By Lemma~\ref{cutorder},
this equality can be expressed by mutual inclusion
of their strict lower cuts. We use the arithmetic
premise $\ar f=g$ to express this equality.

\begin{definition}[Unary calculus $\aw$]\label{unary}
The arithmetic weakest-preexpectation calculus
$\aw$ consists of the following inference rules
for judgments $C:f\Rightarrow g$, where $f,g$
are arithmetic expectations on $\St$ in the same
parameter context. All expectation representations
must satisfy the cut conditions of
Definition~\ref{cutdef}.

\smallskip
\noindent
\textbf{(1) Atomic commands.}
\[
 \mathsf{skip}:f\Rightarrow f
 \ruleid{A-Skip}
\]
\[
 X\leftarrow E:f\Rightarrow f[E/X]
 \ruleid{A-Assn}
\]
\[
 X\xleftarrow{\$}\{a_i:k_i\}:
 f\Rightarrow\sum_i a_i f[k_i/X]
 \ruleid{A-Sample}
\]
Here $f[E/X]$ denotes the expectation satisfying
$f[E/X](s,\eta)=f(s[X\mapsto\sem E s],\eta)$.
The substitution $f[k_i/X]$ is defined analogously.

\smallskip
\noindent
\textbf{(2) Sequential composition and conditionals.}
\[
 \frac{D:f\Rightarrow h\qquad C:h\Rightarrow g}
 {C;D:f\Rightarrow g}
 \ruleid{A-Seq}
\]
\[
 \frac{C:f\Rightarrow h\qquad D:f\Rightarrow j}
 {\ite:f\Rightarrow[B]h+[\neg B]j}
 \ruleid{A-If}
\]

\smallskip
\noindent
\textbf{(3) Equivalence and signed expectations.}
\[
 \frac{C:f\Rightarrow g\qquad
       \ar f=f'\qquad\ar g=g'}
 {C:f'\Rightarrow g'}
 \ruleid{A-Equiv}
\]
\[
 \frac{C:f^+\Rightarrow h\qquad C:f^-\Rightarrow j}
 {C:f\Rightarrow h-j}
 \ruleid{A-Signed}
\]
Here $f^+=\max(f,0)$ and $f^-=\max(-f,0)$.

\smallskip
\noindent
\textbf{(4) While-loops.}
For $W=\wh B C$, the loop rule is
\[
 \frac{C:I\Rightarrow J\qquad
       C:U_{\nv}\Rightarrow V_{\nv}\qquad
       \ar\mathcal A}
 {W:f\Rightarrow I}
 \ruleid{A-While}
\]
where $\nv$ is a fresh logical variable and
$\mathcal A$ is the conjunction of the following
conditions:
\begin{equation}\label{cert}
\begin{gathered}
 f,I,U_{\nv}\geq0,\ 
 I=[\neg B]f+[B]J,\ 
 I\leq U_0,\ 
 [B]V_{\nv}\leq U_{\nv+1},\\
 \forall\ssv\,\forall\zz\,
 \Bigl(\Delta(\zz)\Rightarrow
 \forall k\in\N_{>0}\ \exists\nv\in\N\
 U_{\nv}(\ssv,\zz)\leq 1/k\Bigr).
\end{gathered}
\end{equation}
The first four conditions are universally closed
under the restriction $\Delta(\zz)\land\nv\geq0$.
The last condition explicitly binds $\nv$ by
an existential quantifier.
The first body premise is interpreted in the
inherited context $(\zz,\Delta)$, whereas the
second is interpreted in the extended context
$((\zz,\nv),\Delta(\zz)\land\nv\geq0)$.
The index $\nv$ does not occur free in $f,I,J$
or in the conclusion.
An \emph{exact loop certificate} consists of
$I,J,(U_n)_{n\in\N}$ and $(V_n)_{n\in\N}$,
together with derivations of the two body premises
and validity of the arithmetic conditions
in \eqref{cert}.
\end{definition}

\subsubsection{Soundness and relative completeness}
We now establish the soundness and relative
completeness of the unary calculus.
For related unary completeness results, see
Batz et al.~\cite[Section~12.1]{BatzEtAl2021}.
Related approaches to probabilistic loop
reasoning include Park induction
\cite{HarkEtAl2020} and the lower-bound rule
for $\omega$-invariants
\cite[Definition~5.3 and Theorem~5.9]
{Kaminski2019Calculi}.

\begin{theorem}[Soundness and relative completeness
of the unary calculus]\label{exact}
Let $(\zz,\Delta)$ be a parameter context,
$C$ a command, and $f,g$ arithmetic expectations
in this context. Relative to validity in standard
first-order integer arithmetic, the judgment
$C:f\Rightarrow g$ is derivable in $\aw$ if
and only if $g(s,\eta)=\W_C(f)(s,\eta)$ for
every state $s\in\St$ and every admissible
valuation $\eta$.
\end{theorem}

\begin{proof}
\emph{Soundness.}
We proceed by induction on the height of
the derivation of $C:f\Rightarrow g$.
All equalities and inequalities below are
understood pointwise over states and admissible
parameter valuations.

\smallskip
\noindent
\textbf{Case \textsc{A-Skip}.}
By the semantics of $\mathsf{skip}$, its output
subdistribution at $s$ is $\delta_s$.
Hence $\W_{\mathsf{skip}}(f)(s,\eta)=f(s,\eta)$,
which establishes the soundness of the axiom.

\smallskip
\noindent
\textbf{Case \textsc{A-Assn}.}
The output of $X\leftarrow E$ from $s$ is
the Dirac distribution concentrated at
$s[X\mapsto\sem E s]$.
Therefore,
$\W_{X\leftarrow E}(f)(s,\eta)
=f(s[X\mapsto\sem E s],\eta)
=f[E/X](s,\eta)$.

\smallskip
\noindent
\textbf{Case \textsc{A-Sample}.}
For the sampling command
$X\xleftarrow{\$}\{a_i:k_i\}$,
the output subdistribution from $s$ is
$\sum_i a_i\delta_{s[X\mapsto k_i]}$.
By the definition of weakest preexpectation,
its expectation of $f$ equals
$\sum_i a_i f[k_i/X](s,\eta)$.
Thus the conclusion is semantically valid.

\smallskip
\noindent
\textbf{Case \textsc{A-Seq}.}
By the induction hypotheses applied to
the two premises, we have $h=\W_D(f)$ and
$g=\W_C(h)$. By Lemma~\ref{exit},
$g=\W_C(\W_D(f))=\W_{C;D}(f)$.

\smallskip
\noindent
\textbf{Case \textsc{A-If}.}
The induction hypotheses give $h=\W_C(f)$
and $j=\W_D(f)$. By the semantics of
conditional statements,
$\W_{\ite}(f)=[B]\W_C(f)+[\neg B]\W_D(f)$.
Substituting the two equalities yields
$\W_{\ite}(f)=[B]h+[\neg B]j$, as required.

\smallskip
\noindent
\textbf{Case \textsc{A-Equiv}.}
The induction hypothesis gives $g=\W_C(f)$.
The two valid arithmetic premises establish
$f=f'$ and $g=g'$ by Lemma~\ref{cutorder}.
Consequently, $g'=\W_C(f')$.

\smallskip
\noindent
\textbf{Case \textsc{A-Signed}.}
The induction hypotheses establish
$h=\W_C(f^+)$ and $j=\W_C(f^-)$.
Since $f=f^+-f^-$, linearity of
$\W_C$ gives
$h-j=\W_C(f^+)-\W_C(f^-)=\W_C(f)$.
This proves the soundness of the signed rule.

\smallskip
\noindent
\textbf{Case \textsc{A-While}.}
Let $W=\wh B C$. By the induction hypothesis
applied to the first body premise, we have
$J=\W_C(I)$.
The second body premise is derived in the
extended context
$((\zz,\nv),\Delta(\zz)\land\nv\geq0)$.
Its induction hypothesis therefore gives
$V_n=\W_C(U_n)$ for every $n\in\N$ and every
admissible valuation of the inherited parameters.
Fix an arbitrary admissible valuation $\eta$
and suppress it in the notation.
The arithmetic equation
$I=[\neg B]f+[B]J$ now yields
$I=[\neg B]f+T_{B,C}(I)$.
Similarly, the arithmetic inequality
$[B]V_n\leq U_{n+1}$ yields
$T_{B,C}(U_n)\leq U_{n+1}$ for every $n\in\N$.
Together with $I\leq U_0$, these inequalities
imply $T_{B,C}^n(I)\leq U_n$ for all $n\in\N$.
Indeed, the case $n=0$ follows directly from
$I\leq U_0$. For the induction step, monotonicity
gives $T_{B,C}^{n+1}(I)\leq T_{B,C}(U_n)\leq U_{n+1}$.

By the cut conditions on the single arithmetic
representation of the indexed family, the
expectations $U_n$ are uniformly bounded.
Furthermore, for every state $s$ and every
positive integer $k$, the final arithmetic
condition supplies an $n\in\N$ such that
$U_n(s)\leq1/k$.
Since all $U_n$ are nonnegative, the
Archimedean property implies
$\inf_n U_n(s)=0$.
All the conditions in
Lemma~\ref{residual}(3) are therefore
satisfied. By that lemma, $I=\W_W(f)$.
Since the parameter valuation was arbitrary,
this equality holds throughout the inherited
context. This completes the soundness proof.

\medskip
\emph{Relative completeness.}
We prove by structural induction on $C$ that,
for every parameter context $(\zz,\Delta)$
and every pair of arithmetic expectations $f,g$
in that context, if $g=\W_C(f)$, then
$C:f\Rightarrow g$ admits a finite derivation
in $\aw$.

Throughout the proof, whenever we derive
$C:f\Rightarrow g'$ for an arithmetic
representation $g'$ satisfying
$g'=g$, the rule \textsc{A-Equiv} yields
the required judgment $C:f\Rightarrow g$.
The equality premise is expressible in
first-order arithmetic and is discharged
by the arithmetic oracle.

\smallskip
\noindent
\textbf{Case $C=\mathsf{skip}$.}
The axiom \textsc{A-Skip} gives
$\mathsf{skip}:f\Rightarrow f$.
Since $g=\W_{\mathsf{skip}}(f)=f$,
an application of \textsc{A-Equiv}
establishes the required judgment.

\smallskip
\noindent
\textbf{Case $C=X\leftarrow E$.}
By Lemma~\ref{arithops}, the expectation
$f[E/X]$ has an arithmetic representation.
The axiom \textsc{A-Assn} gives
$X\leftarrow E:f\Rightarrow f[E/X]$.
Since $g=f[E/X]$, the desired judgment
follows by \textsc{A-Equiv}.

\smallskip
\noindent
\textbf{Case $C=X\xleftarrow{\$}\{a_i:k_i\}$.}
Lemma~\ref{arithops} provides an arithmetic
representation of $\sum_i a_i f[k_i/X]$.
Applying \textsc{A-Sample} gives the
corresponding judgment. By the semantics of
sampling, this expectation equals $g$,
so \textsc{A-Equiv} gives the required
conclusion.

\smallskip
\noindent
\textbf{Case of sequential composition.}
Suppose the command is $C;D$ and
$g=\W_{C;D}(f)$. Let $h=\W_D(f)$.
By Theorem~\ref{cuts}, $h$ has an
arithmetic representation in the inherited
parameter context.
By Lemma~\ref{exit}, $g=\W_C(h)$.
Since $C$ and $D$ are strict subcommands
of $C;D$, the induction hypotheses yield
finite derivations of $D:f\Rightarrow h$
and $C:h\Rightarrow g$.
An application of \textsc{A-Seq}
establishes $C;D:f\Rightarrow g$.

\smallskip
\noindent
\textbf{Case of conditional statements.}
Suppose the command is $\ite$.
Let $h=\W_C(f)$ and $j=\W_D(f)$.
Both expectations admit arithmetic
representations by Theorem~\ref{cuts}.
Applying the induction hypotheses to the
two branches gives finite derivations of
$C:f\Rightarrow h$ and $D:f\Rightarrow j$.
The rule \textsc{A-If} therefore yields
$\ite:f\Rightarrow[B]h+[\neg B]j$.
By the semantics of conditional statements,
$g=[B]h+[\neg B]j$. The desired judgment
then follows by \textsc{A-Equiv}.

\smallskip
\noindent
\textbf{Case of while-loops.}
Let $W=\wh B C$ and suppose
$g=\W_W(f)$. We first consider nonnegative
postexpectations, and then extend the result
to arbitrary bounded expectations.

\smallskip
\noindent
\emph{Subcase 1: $f\geq0$.}
We construct an exact loop certificate.
Let $I=\W_W(f)$ and $J=\W_C(I)$.
By Theorem~\ref{cuts}, both expectations
have arithmetic representations in the
inherited context $(\zz,\Delta)$.

For each $n\in\N$, define
$U_n=T_{B,C}^n(I)$ and $V_n=\W_C(U_n)$.
Theorem~\ref{cuts} provides a uniform
arithmetic representation of the entire
family $(U_n)_{n\in\N}$ in the extended
context
$((\zz,\nv),\Delta(\zz)\land\nv\geq0)$.
Applying the same theorem to this extended
context and the postexpectation $U_{\nv}$
provides a uniform arithmetic representation
of $(V_n)_{n\in\N}$.
Since $C$ is a strict subcommand of $W$,
the structural induction hypothesis applies
to $C$ in both parameter contexts.
It therefore gives finite derivations of
$C:I\Rightarrow J $ and $ C:U_{\nv}\Rightarrow V_{\nv}$.
The first derivation is in the inherited
context, and the second is in the extended
context.

It remains to verify the arithmetic
conditions in \eqref{cert}.
Since $f\geq0$, both $I$ and $U_n$ are
nonnegative by positivity of the
weakest-preexpectation transformer.
By Lemma~\ref{residual}, the equality
$I=\W_W(f)$ implies
$I=[\neg B]f+T_{B,C}(I)$.
Since $J=\W_C(I)$, this is equivalent to
$I=[\neg B]f+[B]J$.
By construction, $U_0=I$. Furthermore,
for every $n\in\N$, we have
$[B]V_n =T_{B,C}(U_n) =T_{B,C}^{n+1}(I) =U_{n+1}$.
Thus the initial bound and the inductive
bound in \eqref{cert} are satisfied.
Finally, Lemma~\ref{residual} implies
$T_{B,C}^n(I)(s,\eta)\to0$ for every state
$s$ and admissible valuation $\eta$.
Since $U_n=T_{B,C}^n(I)$, for every positive
integer $k$ there exists an $n\in\N$
such that $U_n(s,\eta)\leq1/k$.
This establishes the final condition
in \eqref{cert}.

All the conditions in $\mathcal A$ are
expressible as arithmetic formulas by
Section~\ref{sec:arithrep}. Their validity
allows the oracle to discharge the
arithmetic premise $\ar\mathcal A$.
We may therefore apply \textsc{A-While}
to obtain a finite derivation of
$W:f\Rightarrow I$. Since
$g=\W_W(f)=I$, an application of
\textsc{A-Equiv} gives
$W:f\Rightarrow g$.

\smallskip
\noindent
\emph{Subcase 2: arbitrary bounded $f$.}
Let $f^+=\max(f,0)$ and $f^-=\max(-f,0)$.
By Lemma~\ref{arithops}, both are
nonnegative arithmetic expectations.
Put $h=\W_W(f^+)$ and $j=\W_W(f^-)$.
By Theorem~\ref{cuts}, both expectations
are arithmetically representable.
Applying the nonnegative subcase just
established for the same loop $W$ gives
finite derivations of
$W:f^+\Rightarrow h$ and
$W:f^-\Rightarrow j$.
The rule \textsc{A-Signed} then yields
$W:f\Rightarrow h-j$.
By linearity,
$h-j=\W_W(f^+)-\W_W(f^-)
=\W_W(f)=g$.
The desired judgment follows by
\textsc{A-Equiv}.
\end{proof}

Theorem~\ref{exact} establishes that every
arithmetically representable weakest
preexpectation admits a finite derivation
in the unary calculus. Moreover, the result
holds uniformly in logical parameters,
including indices ranging over infinitely
many expectations.
We can therefore apply the unary calculus
independently to the two indexed families
of expectations introduced in
Definition~\ref{canonical}. In the next
section, we show how to combine the resulting
unary derivations to establish the relative
completeness of PRHL.

\section{Relational weakest preconditions and relative completeness}\label{sec:boolean}
Theorem~\ref{cuts} supplies arithmetic formulas for the transformed
tests. Theorem~\ref{exact} supplies finite derivations certifying that
these formulas denote the exact weakest preexpectations. We combine
the two results by keeping the test index free in each unary derivation
and quantifying over it only when we return to a Boolean judgment.

The following table distinguishes the three judgments used in the proof of
Theorem~\ref{main}. The first two transform quantitative assertions.
The third expresses the original Boolean specification.

\begin{center}
\begin{tabular}{@{}l@{\qquad}p{.56\linewidth}@{}}
\toprule
Judgment & Interpretation\\
\midrule
$C:f\Rightarrow g$ & The postexpectation $f$ gives the preexpectation $g=\W_C(f)$.\\[3pt]
$\test'\xleftarrow{C\sim D}\test$ & The output tests $\test$ give the input tests $\test'$ on pairs of subdistributions.\\[3pt]
$\turn\goal$ & From any input pair satisfying $\varphi$, the outputs admit a coupling supported on $\psi$.\\
\bottomrule
\end{tabular}
\end{center}
In the first row the postexpectation comes first. In the second
row the postcondition appears on the right, as in the third row.

\subsection{Backward transformation}
For $\test=(d,f_i,g_i)$ define its exact backward transformation by
\[
 \operatorname{twp}(C\sim D,\test)=(d,\W_C(f_i),\W_D(g_i)).
\]
The transformation moves each test on output subdistributions back to a test on input subdistributions. More precisely, for all
$\mu,\nu$ and valuations $\eta$,
\begin{equation}\label{preimage}
 (\mu,\nu)\models_\eta \operatorname{twp}(C\sim D,\test)
 \quad\Longleftrightarrow\quad
 (\sem C(\mu),\sem D(\nu))\models_\eta\test .
\end{equation}
For each enabled index, Lemma~\ref{duality} gives
$\pair{\mu}{\W_C(f_i)}=\pair{\sem C(\mu)}{f_i}$ on the left and
$\pair{\nu}{\W_D(g_i)}=\pair{\sem D(\nu)}{g_i}$ on the right.
For Dirac inputs $\delta_s,\delta_t$, the transformed comparison is a
comparison of values at $s,t$. Its arithmetic translation will serve as
the last premise of the Boolean endpoint rule.

We write $\test'\xleftarrow{C\sim D}\test$ for a backward
transformation from output tests $\test$ to input tests $\test'$.
We omit the inherited parameters $\zz$ from $d(\iota,\zz)$.
For the canonical family, $d$ depends only on $\iota$.

\begin{definition}[The relational proof system]\label{end}
The system $\inv$ uses expectation-test assertions $(d,f_i,g_i)$
with arithmetic components. Its transformation rules are
\[
 \frac{C:f_{\iota}\Rightarrow h_{\iota}\quad D:g_{\iota}\Rightarrow j_{\iota}}
 {(d,h_i,j_i)\xleftarrow{C\sim D}(d,f_i,g_i)}\ruleid{Test-Back}
\qquad
 \frac{\test_0\xleftarrow{A\sim B}\test_1\quad
       \test_1\xleftarrow{C\sim D}\test_2}
 {\test_0\xleftarrow{A;C\sim B;D}\test_2}\ruleid{Test-Seq}
\]
In \textsc{Test-Back}, each unary premise uses a single representation
of each family with a fresh free variable $\iota$ ranging over all
integers, including disabled indices.
In \textsc{Test-Seq} the middle family must be identical in
both premises up to renaming bound variables. All three families use the
same restriction. In \textsc{Test-End} the index is universally bound
inside the arithmetic premise and cannot occur free in $\varphi$ or $\psi$.
The two Boolean rules of $\inv$ are
\[
 \frac{(d,h_i,j_i)\xleftarrow{C\sim D}\test_\psi\qquad
 \ar(\varphi^{\mathrm{ar}}_{\ssv,\ttv}\to\forall\iota\,(d(\iota)\to h_{\iota}(\ssv,\zz)\le j_{\iota}(\ttv,\zz)))}
 {\turn\goal}\ruleid{Test-End}
\]
\[
 \frac{\ar(\varphi\to\varphi')^{\mathrm{ar}}_{\ssv,\ttv}\quad\turn\tr{\varphi'} C D{\psi'}
       \quad\ar(\psi'\to\psi)^{\mathrm{ar}}_{\bar u,\bar v}}
 {\turn\goal}\ruleid{Consequence}
\] 
\end{definition}

In \textsc{Test-Back}, instantiating $\iota$ with $i$ selects $f_i$
on the left and $g_i$ on the right. The two unary derivations handle
loops independently by \textsc{A-While}. 
The semantic calculation in \eqref{preimage} uses standard backward
transformation of distribution predicates. Compare
Zhang et al.~\cite[Theorem~6.6]{ZhangEtAl2024} for linear hyperquantities.
The rules \textsc{Test-Seq} and \textsc{Consequence} allow proofs
to reuse intermediate test families and previously established
Boolean judgments. The completeness argument below needs only
\textsc{Test-Back} and \textsc{Test-End} in the relational calculus.
\begin{lemma}[Exactness of backward test transformations]\label{back}
A transformation $(d,h_i,j_i)\xleftarrow{C\sim D}(d,f_i,g_i)$ is derivable
if and only if $h_i=\W_C(f_i)$ and $j_i=\W_D(g_i)$ for every index.
\end{lemma}
\begin{proof}
For the forward direction, induct on the transformation derivation.
If its last rule is \textsc{Test-Back}, soundness in
Theorem~\ref{exact} gives both equalities at every valuation of the
fresh index $\iota$. This includes indices disabled by $d$.

Suppose the last rule is \textsc{Test-Seq}, with programs $A;C$ and
$B;D$. Write $(d,p_i,q_i)$ for the common intermediate family.
By the induction hypothesis for the right premise,
$p_i=\W_C(f_i)$ and $q_i=\W_D(g_i)$ for every $i$.
The left premise gives $h_i=\W_A(p_i)$ and $j_i=\W_B(q_i)$.
Substitution and Lemma~\ref{exit} yield $h_i=\W_{A;C}(f_i)$
and $j_i=\W_{B;D}(g_i)$.

Conversely, assume both equalities hold for every index and every
admissible valuation of the inherited parameters. Each family has a
single arithmetic representation with free index $\iota$. Applying
relative completeness in Theorem~\ref{exact} in this extended context
gives two finite derivations, one of $C:f_\iota\Rightarrow h_\iota$
and one of $D:g_\iota\Rightarrow j_\iota$.
One application of \textsc{Test-Back} gives the required transformation.
\end{proof}

\subsection{A Boolean weakest precondition}
For an arithmetic postcondition $\psi$ take the exact output of the
backward transformation of $\test_\psi$ and denote its components by
$(d,h_i,j_i)$. By Theorem~\ref{cuts} these components have arithmetic
representations. We define the relational assertion
$\operatorname{wp}_{\mathrm{test}}(C\sim D,\psi)$ by specifying its arithmetic
translation as follows.
\begin{equation}\label{wp}
 \bigl(\operatorname{wp}_{\mathrm{test}}(C\sim D,\psi)\bigr)^{\mathrm{ar}}_{\ssv,\ttv}
 :=\forall\iota\in\Z\ (d(\iota)\Rightarrow h_{\iota}(\ssv,\zz)\le j_{\iota}(\ttv,\zz)).
\end{equation}
For precision, if $L_h,L_j$ are the two formulas representing the
families, the right side expands to
\[
 \forall\iota,p,q\ \bigl((d(\iota)\land q>0\land L_h(\ssv,\zz,\iota,p,q))
                  \Rightarrow L_j(\ttv,\zz,\iota,p,q)\bigr).
\]
All variables in this display range over integers. The formulas $L_h,L_j$
come from the program syntax. Neither a real-valued function variable nor
a satisfaction predicate for arithmetic appears in the expanded formula.
To obtain the relational assertion, simultaneously replace
the free coordinates $\ssv,\ttv$ on the right of \eqref{wp} by
$\bar X^1,\bar X^2$, respectively, avoiding capture. Translating
the resulting assertion as in Section~\ref{sec:assert} recovers
the arithmetic formula up to renaming of bound variables.
The proof uses the classical weakest-precondition principle
\cite{Dijkstra1975,Cook1978} with the coupling criterion of Lemma~\ref{hall}.
\begin{lemma}[Relational weakest precondition]\label{endpoint}
For every arithmetic relational assertion $\varphi$,
\[
 \models\goal\quad\Longleftrightarrow\quad
 \ar\Bigl(\varphi^{\mathrm{ar}}_{\ssv,\ttv}\Rightarrow
 \bigl(\operatorname{wp}_{\mathrm{test}}(C\sim D,\psi)\bigr)^{\mathrm{ar}}_{\ssv,\ttv}\Bigr).
\]
Moreover, $\operatorname{wp}_{\mathrm{test}}(C\sim D,\psi)$ is itself a valid precondition for
$C\sim D$ and $\psi$.
\end{lemma}
\begin{proof}
Fix input states $s,t$ and a valuation $\eta$ of the logical parameters.
We have
\begin{align*}
 &(s,t)\models_\eta\operatorname{wp}_{\mathrm{test}}(C\sim D,\psi)\\
 &\iff (\delta_s,\delta_t)\models_\eta
          \operatorname{twp}(C\sim D,\test_\psi)\\
 &\iff (\sem C s,\sem D t)\models_\eta\test_\psi\\
 &\iff (\sem C s,\sem D t)\in(\sem\psi_\eta)^\#.
\end{align*}
The first equivalence follows from~\eqref{wp}, since pairing a test
with a Dirac mass evaluates it at the corresponding state.
The second follows from~\eqref{preimage} and the identities
$\sem C(\delta_s)=\sem C s$ and $\sem D(\delta_t)=\sem D t$.
The third is Lemma~\ref{tests}.

By Definition~\ref{valid}, the judgment is valid precisely when
every input satisfying $\varphi$ satisfies the last condition.
Translating the first condition into arithmetic and universally
closing the resulting implication gives the claimed equivalence.
Taking $\varphi$ to be the displayed weakest precondition itself
proves its validity. Every other valid precondition implies it.
\end{proof}

\subsection{Soundness and relative completeness}
The weakest precondition separates the two obligations in a proof by
\textsc{Test-End}. The program premise certifies that the backward tests
are exact. The arithmetic premise checks that the input assertion implies
the condition expressed by those tests.

\begin{theorem}[Soundness and relative completeness]\label{main}
For all commands $C,D$ of Section~\ref{sec:sem} and all arithmetic
relational assertions $\varphi,\psi$, $\inv$ is sound and relatively complete
under ordinary coupling semantics. With standard first-order integer
arithmetic validity as the sole oracle, we have
\[
 \models\goal\quad\Longleftrightarrow\quad \turn\goal .
\]
Every valid judgment admits a finite derivation without assuming
almost-sure termination or structural similarity of the two programs.
\end{theorem}
\begin{proof}
\emph{Relative completeness.}
Assume $\models\goal$. By Lemma~\ref{endpoint},
\begin{equation}\label{wpimp}
 \ar\Bigl(\varphi^{\mathrm{ar}}_{\ssv,\ttv}\Rightarrow
 \bigl(\operatorname{wp}_{\mathrm{test}}(C\sim D,\psi)\bigr)^{\mathrm{ar}}_{\ssv,\ttv}\Bigr).
\end{equation}
Write $\test_\psi=(d,f_i,g_i)$ and choose the representations
$h_i=\W_C(f_i)$ and $j_i=\W_D(g_i)$ from \eqref{wp}.
Theorem~\ref{cuts} supplies these uniformly in the parameters $(\zz,\iota)$.
By Lemma~\ref{back} we have a finite derivation of
$(d,h_i,j_i)\xleftarrow{C\sim D}\test_\psi $.
This is the first premise of \textsc{Test-End}. Expanding \eqref{wp}
in \eqref{wpimp} gives its second premise,
\[
 \ar\bigl(\varphi^{\mathrm{ar}}_{\ssv,\ttv}\Rightarrow
 \forall\iota\,(d(\iota)\Rightarrow h_{\iota}(\ssv,\zz)\le j_{\iota}(\ttv,\zz))\bigr).
\]
The two premises use the same cut formulas for $h_i$ and $j_i$.
Each unary derivation treats $\iota$ as a free variable over all
integers, including disabled indices. Consequently, two finite unary
derivations suffice for the entire family. The arithmetic implication binds $\iota$ universally. The oracle discharges the latter, and \textsc{Test-End}
yields $\turn\goal$.

\emph{Soundness.}
Induct on the height of a Boolean derivation. If the last rule is
\textsc{Test-End}, Lemma~\ref{back} identifies the two families in
its transformation premise with $\W_C(f_i)$ and $\W_D(g_i)$ at every
index. By \eqref{wp}, its arithmetic premise therefore gives
\eqref{wpimp}. Lemma~\ref{endpoint} yields $\models\goal$.

If the last rule is \textsc{Consequence}, let $(s,t)\models_\eta\varphi$.
The first implication gives $(s,t)\models_\eta\varphi'$. By induction
there is a coupling of $\sem C s$ and $\sem D t$ supported on
$\sem{\psi'}_\eta$. The second implication gives
$\sem{\psi'}_\eta \subseteq\sem\psi_\eta$, so the same coupling witnesses the
required postcondition. These are all Boolean rules.
\end{proof}

\subsection{An illustrative example}

We illustrate the relational calculus by comparing two
probabilistic programs with different control structures.
Neither program terminates almost surely, and their output
subdistributions are different. Nevertheless, we can derive
a relational specification by reasoning about the two
programs independently and comparing their transformed
expectation tests.

\begin{example}[Comparison of two probabilistic programs]
\label{ex:relational}

Consider two integer-valued program variables $X$ and $Y$.
The variable $X$ stores an initial value, while $Y$ is used
both as a control variable and as a random increment.
Let
\[
\begin{aligned}
 A &:= Y\xleftarrow{\$}
 \{\tfrac14:0,\tfrac14:1,\tfrac14:2,\tfrac14:3\},\\
 B &:= \mathsf{if}\ Y=2\ \mathsf{then}\ A\
       \mathsf{else}\ \mathsf{skip},\\
 C &:= Y\leftarrow 2\ ;\
       \mathsf{while}\ Y\geq2\ \mathsf{do}\ B,\\
 D &:= Y\xleftarrow{\$}
 \{\tfrac16:0,\tfrac12:1,\tfrac13:3\}\ ;\
 \mathsf{while}\ Y=3\ \mathsf{do}\ \mathsf{skip}.
\end{aligned}
\]

In program $C$, sampling the value $2$ causes another
sampling step, whereas sampling the value $3$ causes
the program to diverge.
The values $0$ and $1$ cause the loop to terminate.
Program $D$ samples only once and diverges precisely
when the sampled value is $3$.
Let $\varphi$ be $X^1\leq X^2$ and let $\psi$ be
$X^1+Y^1\leq X^2+Y^2$.
We establish
$
 \turn\tr{\varphi}{C}{D}{\psi}.
$
Moreover, we show that $\varphi$ is the weakest
precondition of $C\sim D$ with respect to $\psi$.
\end{example}

\paragraph{Unary reasoning for the left program.}

Fix a bounded nonnegative arithmetic expectation $f$.
For $i\in\Z$, write $f^{(i)}(s)=f(s[Y\mapsto i])$.
Let $W=\wh{Y\geq2}{B}$ and define
\[
 I(s)=
 \begin{cases}
 f(s), & s(Y)<2,\\
 \tfrac13(f^{(0)}(s)+f^{(1)}(s)), & s(Y)=2,\\
 0, & s(Y)>2.
 \end{cases}
\]
We claim that $W:f\Rightarrow I$ is derivable
by \textsc{A-While}.

Let $G$ denote the guard $Y\geq2$.
For every state $s$ with $s(Y)=2$, the sampling
and conditional rules give
$
 \W_B(I)(s)
  =\tfrac14
 \bigl(f^{(0)}(s)+f^{(1)}(s)+I(s)+0\bigr) =\tfrac13(f^{(0)}(s)+f^{(1)}(s)) =I(s).
$
If $s(Y)>2$, the body executes $\mathsf{skip}$,
and hence $\W_B(I)(s)=I(s)=0$.
It follows that $I=[\neg G]f+T_{G,B}(I)$.

To establish exactness, define $U_0=I$ and
$U_{n+1}=[Y=2]\,4^{-n}I$ for every $n\in\N$.
The family $(U_n)_{n\in\N}$ is uniformly bounded
and admits a uniform arithmetic representation,
since $n\mapsto4^n$ is computable and
$r<4^{-n}I(s)$ is equivalent to $4^nr<I(s)$.

The invariant equation gives
$T_{G,B}(U_0)=[Y=2]I=U_1$.
For every $n\geq1$, the expectation $U_n$
vanishes outside the states satisfying $Y=2$.
Thus only the sampling outcome $Y=2$ contributes
to $\W_B(U_n)$ when the current value of $Y$
is $2$. This outcome has probability $1/4$,
so $T_{G,B}(U_n)=U_{n+1}$.
Finally, $U_n(s)\to0$ for every state $s$.

The required body judgments follow from
\textsc{A-Skip}, \textsc{A-Sample},
\textsc{A-If} and \textsc{A-Equiv}.
All arithmetic side conditions of
\textsc{A-While} are satisfied.
Applying \textsc{A-Assn} and \textsc{A-Seq}
to the initialization of $Y$, we obtain
$
 C:f\Rightarrow\tfrac13f^{(0)}+\tfrac13f^{(1)}.
$

\paragraph{Unary reasoning for the right program.}

Consider the loop
$W'=\wh{Y=3}{\mathsf{skip}}$.
For a bounded nonnegative arithmetic expectation
$g$, define $J=[Y\neq3]g$.
The invariant equation holds since $J$ vanishes
on every state satisfying the guard.
Moreover, $V_0=J$ and $V_n=0$ for $n\geq1$
satisfy the residual-bound conditions.
Thus \textsc{A-While} yields $W':g\Rightarrow J$.

Applying \textsc{A-Sample} and \textsc{A-Seq},
we obtain
$
 D:g\Rightarrow\tfrac16g^{(0)}+\tfrac12g^{(1)},
$
where $g^{(i)}(t)=g(t[Y\mapsto i])$.
By \textsc{A-Signed}, both unary calculations
extend to bounded signed arithmetic expectations.
In particular, taking $f=g=1$ gives
$\W_C(1)=\W_D(1)=2/3$.
Hence both programs diverge with probability
$1/3$.

\paragraph{Backward transformation of the canonical tests.}

Let $\test_\psi=(d,f_i,g_i)$ be the canonical
family of Definition~\ref{canonical}.
The preceding unary derivations are uniform
in the free test index.
By \textsc{Test-Back}, we obtain
$(d,h_i,j_i)\xleftarrow{C\sim D}\test_\psi$,
where
\[
\begin{aligned}
 h_i(s)&=\tfrac13 f_i(s[Y\mapsto0])
         +\tfrac13 f_i(s[Y\mapsto1]),\\
 j_i(t)&=\tfrac16 g_i(t[Y\mapsto0])
         +\tfrac12 g_i(t[Y\mapsto1]).
\end{aligned}
\]
For the two constant tests $1$ and $-1$,
the transformed expectations agree because
both programs have termination probability
$2/3$.

It remains to consider the finite-set tests.
Fix input states $s,t$ satisfying $\varphi$,
and abbreviate $s_a=s[Y\mapsto a]$ and
$t_b=t[Y\mapsto b]$.
For every finite set $A\subseteq\St$, the
required inequality is
$
 \tfrac13\mathbf 1_A(s_0)
 +\tfrac13\mathbf 1_A(s_1)
 \leq
 \tfrac16\mathbf 1_{R[A]}(t_0)
 +\tfrac12\mathbf 1_{R[A]}(t_1),
$
where $R=\sem\psi$.

Since $s(X)\leq t(X)$, we have
$(s_0,t_0)\in R$, $(s_0,t_1)\in R$ and
$(s_1,t_1)\in R$.
We distinguish three cases.

\begin{itemize}
\item If $s_0\in A$, then both $t_0$ and $t_1$
belong to $R[A]$. The right-hand side is
$2/3$, which bounds the left-hand side.

\item If $s_0\notin A$ and $s_1\in A$, then
$t_1\in R[A]$. The left-hand side is $1/3$,
whereas the right-hand side is at least $1/2$.

\item If neither $s_0$ nor $s_1$ belongs to $A$,
the left-hand side is zero.
\end{itemize}

Thus every enabled canonical test satisfies
the required inequality.
The case distinction is expressible in
first-order arithmetic using the membership
formula for finite-set codes.
Consequently, the arithmetic premise of
\textsc{Test-End} holds, and we conclude
$\turn\tr{\varphi}{C}{D}{\psi}$.

\paragraph{Minimality of the precondition.}

Suppose that $s(X)>t(X)$.
Consider the finite set $A=\{s_1\}$.
Since $s(X)+1>t(X)+1$, neither $t_0$ nor $t_1$
belongs to $R[A]$.
The corresponding transformed expectation
inequality would therefore require
$1/3\leq0$, which is false.

Hence every input pair violating $\varphi$
also violates the relational weakest
precondition. Together with the preceding
derivation, this establishes
$
 \operatorname{wp}_{\mathrm{test}}(C\sim D,\psi)
 \equiv X^1\leq X^2.
$

The two loops have different guards and bodies,
and the left program may perform arbitrarily
many sampling steps, whereas the right program
performs exactly one.
The derivation requires neither a synchronization
of their executions nor an almost-sure termination
assumption.

\begin{remark}
For a bounded nonnegative $I$ satisfying the invariant equation,
almost-sure termination from every state implies the residual condition.
Indeed, if $I\leq M$, then $0\leq T_{G,B}^n(I)\leq M T_{G,B}^n(1)$,
and the probability of completing at least $n$ iterations tends to
zero under almost-sure termination. The converse fails in this example.
Starting from a state $s$ with $s(Y)=2$, we have
$\lim_{n\to\infty}T_{G,B}^n(1)(s)=1/3$,
since the loop diverges with probability $1/3$.
Nevertheless,
$\lim_{n\to\infty}T_{G,B}^n(I)(s)=0$.
The residual-bound condition requires only the
vanishing of the contribution of the candidate
invariant along continuing executions.
It permits a positive probability of divergence
whenever those executions make no contribution
to the limiting expectation.
\end{remark}

\section{Related Work}\label{sec:discussion}
\label{sec:related}

\paragraph{Relative completeness of probabilistic
relational Hoare logic.}
Sun, Zhao, and Mingalieva%
~\cite{SunZhaoMingalieva2026} developed weakest
precondition calculi and established relative
completeness for several fragments of PRHL.
Their results concern structurally similar
programs.
Avanzini et al.~\cite{AvanziniEtAl2025} introduced
eRHL, a quantitative probabilistic relational
Hoare logic based on relational expectations.
Among other results, they established a
characterization of valid PRHL judgments in terms
of derivability in eRHL for almost-surely
terminating programs.

The present work establishes relative completeness
for arbitrary pairs of programs in the probabilistic
while-language considered here, without requiring
either structural similarity or almost-sure
termination.
We retain Boolean relational assertions and their
ordinary coupling semantics, while introducing
auxiliary judgments about expectations to support
the derivation of relational judgments.

The difference matters when probability mass is lost through
nontermination. The quantitative semantics of eRHL uses
star-couplings, which represent missing mass by a distinguished
point~\cite{AvanziniEtAl2025}. Our tests compare the original output
subdistributions directly. Even for the postcondition $\top$, an
ordinary coupling requires equal termination probabilities.
The two constant tests enforce precisely this requirement.

\paragraph{Couplings and relational program verification.}
Couplings play a central role in probabilistic
relational reasoning~\cite{BartheEtAl2015}.
Maillard et al.~\cite{MaillardEtAl2020} developed
a general framework for relational program logics
that accommodates coupling-based reasoning.
Aguirre et al.~\cite{AguirreEtAl2021} studied
relational preexpectation semantics based on
Kantorovich lifting and identified limitations
of compositional reasoning with exact relational
preexpectations.

Our approach draws on Strassen's theorem%
~\cite{Strassen1965} to characterize the existence
of a coupling satisfying a relational postcondition
by a family of expectation inequalities.
This characterization allows us to reason about
the two programs independently using unary weakest
preexpectations.
In particular, the two derivations can follow
their respective program structures without
requiring an alignment between the programs
or the construction of intermediate couplings.

\paragraph{Weakest preexpectations and expressiveness.}
The weakest preexpectation semantics of
probabilistic programs provides the semantic
foundation for our unary calculus%
~\cite{McIverMorgan2005}.
Batz et al.~\cite{BatzEtAl2021} established
expressiveness results for probabilistic
expectation languages using Dedekind cuts.
Their work provides an important basis for
our arithmetic representation of expectations.

Building on these ideas, we establish uniform
arithmetic representations of weakest
preexpectations and their guarded iterates.
We also characterize exact loop invariants
using residual bounds, which allow us to reason
about loops that may fail to terminate almost
surely.
Together, these results enable us to represent
an infinite family of relational tests within
first-order integer arithmetic and to derive
valid PRHL judgments by finite proofs relative
to arithmetic validity.

\section{Conclusion and Future Work}\label{sec:conclusion}

We have established a sound and relatively complete
proof system for probabilistic relational Hoare
logic without assuming almost-sure termination
or structural similarity between the two programs.
Our approach reduces relational reasoning to
unary weakest preexpectation reasoning through
a characterization of couplings by expectation
inequalities.
The resulting proof system admits finite
derivations relative solely to validity in
first-order integer arithmetic.

Several directions remain for future work.
One is to extend our results to probabilistic
programs with continuous sampling.
Another is to investigate the relative completeness
of quantum relational Hoare logic without assuming
almost-sure termination.
In particular, we plan to explore whether suitable
characterizations of quantum couplings can support
a similar reduction from relational reasoning to
unary quantum program verification.


\begin{acks}
The authors used ChatGPT (OpenAI) to assist with drafting and
organizing the manuscript, revising the language, exploring proof
strategies, and developing mathematical arguments, examples, and
proofs. The authors take responsibility for the accuracy and
originality of the manuscript, including its proofs and references.
\end{acks}

\section*{Competing interests}
The authors declare that they have no known competing financial interests or
personal relationships that could have appeared to influence the work
reported in this paper.

\section*{Data availability}
No data were used for the research described in this article.

\bibliographystyle{ACM-Reference-Format}
\bibliography{PRHL_TOCL_refs}

@article{AguirreEtAl2021,
  author  = {Aguirre, Alejandro and Barthe, Gilles and Hsu, Justin and Kaminski, Benjamin Lucien and Katoen, Joost-Pieter and Matheja, Christoph},
  title   = {A pre-expectation calculus for probabilistic sensitivity},
  journal = {Proceedings of the ACM on Programming Languages},
  volume  = {5},
  number  = {POPL},
  pages   = {52:1--52:28},
  year    = {2021},
  doi     = {10.1145/3434333}
}

@article{AvanziniEtAl2025,
  author  = {Avanzini, Martin and Barthe, Gilles and Davoli, Davide and Gr{\'e}goire, Benjamin},
  title   = {A quantitative probabilistic relational {Hoare} logic},
  journal = {Proceedings of the ACM on Programming Languages},
  volume  = {9},
  number  = {POPL},
  pages   = {1167--1195},
  year    = {2025},
  doi     = {10.1145/3704876}
}

@inproceedings{BartheGregoireBeguelin2009,
  address = {New York, NY, USA},
  author    = {Barthe, Gilles and Gr{\'e}goire, Benjamin and Zanella-B{\'e}guelin, Santiago},
  title     = {Formal certification of code-based cryptographic proofs},
  booktitle = {Proceedings of the 36th ACM SIGPLAN-SIGACT Symposium on Principles of Programming Languages (POPL)},
  pages     = {90--101},
  publisher = {ACM},
  year      = {2009},
  doi       = {10.1145/1480881.1480894}
}

@article{BartheEtAl2013,
  author  = {Barthe, Gilles and K{\"o}pf, Boris and Olmedo, Federico and Zanella-B{\'e}guelin, Santiago},
  title   = {Probabilistic relational reasoning for differential privacy},
  journal = {ACM Transactions on Programming Languages and Systems},
  volume  = {35},
  number  = {3},
  pages   = {9:1--9:49},
  year    = {2013},
  doi     = {10.1145/2492061}
}

@inproceedings{BartheEtAl2015,
  address = {Berlin, Heidelberg},
  author    = {Barthe, Gilles and Espitau, Thomas and Gr{\'e}goire, Benjamin and Hsu, Justin and Stefanesco, L{\'e}o and Strub, Pierre-Yves},
  title     = {Relational reasoning via probabilistic coupling},
  booktitle = {Logic for Programming, Artificial Intelligence, and Reasoning (LPAR 2015)},
  pages     = {387--401},
  publisher = {Springer},
  year      = {2015},
  doi       = {10.1007/978-3-662-48899-7_27}
}

@incollection{BartheHsu2020,
  address = {Cambridge, UK},
  author    = {Barthe, Gilles and Hsu, Justin},
  title     = {Probabilistic couplings from program logics},
  booktitle = {Foundations of Probabilistic Programming},
  editor    = {Barthe, Gilles and Katoen, Joost-Pieter and Silva, Alexandra},
  pages     = {145--184},
  publisher = {Cambridge University Press},
  year      = {2020},
  doi       = {10.1017/9781108770750.006}
}

@article{Cook1978,
  author  = {Cook, Stephen A.},
  title   = {Soundness and completeness of an axiom system for program verification},
  journal = {SIAM Journal on Computing},
  volume  = {7},
  number  = {1},
  pages   = {70--90},
  year    = {1978},
  doi     = {10.1137/0207005}
}

@article{Dijkstra1975,
  author  = {Dijkstra, Edsger W.},
  title   = {Guarded commands, nondeterminacy and formal derivation of programs},
  journal = {Communications of the ACM},
  volume  = {18},
  number  = {8},
  pages   = {453--457},
  year    = {1975},
  doi     = {10.1145/360933.360975}
}

@book{Lindvall2002,
  address = {Mineola, NY, USA},
  author    = {Lindvall, Torgny},
  title     = {Lectures on the Coupling Method},
  publisher = {Dover Publications},
  year      = {2002},
  isbn      = {9780486421452}
}

@article{RandZdancewic2015,
  author  = {Rand, Robert and Zdancewic, Steve},
  title   = {{VPHL}: A verified partial-correctness logic for probabilistic programs},
  journal = {Electronic Notes in Theoretical Computer Science},
  volume  = {319},
  pages   = {351--367},
  year    = {2015},
  doi     = {10.1016/j.entcs.2015.12.021}
}

@article{Strassen1965,
  author  = {Strassen, Volker},
  title   = {The existence of probability measures with given marginals},
  journal = {The Annals of Mathematical Statistics},
  volume  = {36},
  number  = {2},
  pages   = {423--439},
  year    = {1965},
  doi     = {10.1214/aoms/1177700153}
}

@inproceedings{SunZhaoMingalieva2026,
  address = {Cham, Switzerland},
  author    = {Sun, Xin and Zhao, Zhiguang and Mingalieva, Alina},
  title     = {Weakest precondition and relative completeness of some fragments of probabilistic relational {Hoare} logic},
  booktitle = {Dynamic Logic. New Trends and Applications},
  editor    = {Wang, Jing and Madeira, Alexandre and Li, Lei},
  series    = {Lecture Notes in Computer Science},
  volume    = {16472},
  pages     = {79--95},
  publisher = {Springer},
  year      = {2026},
  doi       = {10.1007/978-3-032-22626-6_5}
}

@article{FoleyH71,
  doi = {10.1093/comjnl/14.4.391},
  author  = {Foley, M. and Hoare, C. A. R.},
  title   = {Proof of a recursive program: Quicksort},
  journal = {The Computer Journal},
  volume  = {14},
  number  = {4},
  pages   = {391--395},
  year    = {1971}
}

@book{AptBO09,
  address = {London, UK},
  author    = {Apt, Krzysztof R. and de Boer, Frank S. and Olderog, Ernst-R{\"u}diger},
  title     = {Verification of Sequential and Concurrent Programs},
  edition   = {3},
  series    = {Texts in Computer Science},
  publisher = {Springer},
  year      = {2009},
  doi       = {10.1007/978-1-84882-745-5}
}

@article{SunLi26,
  author  = {Sun, Xin and Li, Xiang},
  title   = {Contract and {Hoare} Logic for Recursive Probabilistic Programs},
  journal = {Logic Journal of the IGPL},
  year    = {2026},
  note    = {Accepted for publication}
}

@article{Hartog02,
  author  = {den Hartog, J. I. and de Vink, E. P.},
  title   = {Verifying probabilistic programs using a {Hoare}-like logic},
  journal = {International Journal of Foundations of Computer Science},
  volume  = {13},
  number  = {3},
  pages   = {315--340},
  year    = {2002},
  doi     = {10.1142/S012905410200114X}
}

@inproceedings{SunSBLC25,
  address = {Cham, Switzerland},
  author    = {Sun, Xin and Su, Xingchi and Bian, Xiaoning and Cui, Anran},
  title     = {Satisfaction-Based Probabilistic {Hoare} Logic with While Loop: Weakest Precondition and Relative Completeness},
  booktitle = {Dynamic Logic. New Trends and Applications},
  editor    = {Wang, Jing and Madeira, Alexandre and Li, Lei},
  series    = {Lecture Notes in Computer Science},
  volume    = {16472},
  pages     = {58--78},
  publisher = {Springer},
  year      = {2026},
  doi       = {10.1007/978-3-032-22626-6_4}
}

@article{Ying11,
  doi = {10.1145/2049706.2049708},
  author  = {Ying, Mingsheng},
  title   = {Floyd--{Hoare} logic for quantum programs},
  journal = {ACM Transactions on Programming Languages and Systems},
  volume  = {33},
  number  = {6},
  pages   = {19:1--19:49},
  year    = {2011}
}

@article{Unruh19,
  author  = {Unruh, Dominique},
  title   = {Quantum relational {Hoare} logic},
  journal = {Proceedings of the ACM on Programming Languages},
  volume  = {3},
  number  = {POPL},
  pages   = {33:1--33:31},
  year    = {2019},
  doi     = {10.1145/3290346}
}

@article{DengF22,
  doi = {10.1016/j.tcs.2022.02.017},
  author  = {Deng, Yuxin and Feng, Yuan},
  title   = {Formal semantics of a classical-quantum language},
  journal = {Theoretical Computer Science},
  volume  = {913},
  pages   = {73--93},
  year    = {2022}
}

@article{Sun26QHL,
  author  = {Sun, Xin and Su, Xingchi and Bian, Xiaoning and Wu, Huiwen},
  title   = {Weakest precondition calculus and relative completeness of satisfaction-based quantum {Hoare} logic},
  journal = {Quantum Information Processing},
  volume  = {25},
  pages   = {273},
  year    = {2026},
  doi     = {10.1007/s11128-026-05296-w}
}

@book{McIverMorgan2005,
  address = {New York, NY, USA},
  author    = {McIver, Annabelle and Morgan, Carroll},
  title     = {Abstraction, Refinement and Proof for Probabilistic Systems},
  series    = {Monographs in Computer Science},
  publisher = {Springer},
  year      = {2005},
  doi       = {10.1007/b138392}
}

@article{HarkEtAl2020,
  author  = {Hark, Marcel and Kaminski, Benjamin Lucien and Giesl, J{\"u}rgen and Katoen, Joost-Pieter},
  title   = {Aiming Low Is Harder: Induction for Lower Bounds in Probabilistic Program Verification},
  journal = {Proceedings of the ACM on Programming Languages},
  volume  = {4},
  number  = {POPL},
  pages   = {37:1--37:28},
  year    = {2020},
  doi     = {10.1145/3371105}
}

@article{BatzEtAl2021,
  author  = {Batz, Kevin and Kaminski, Benjamin Lucien and Katoen, Joost-Pieter and Matheja, Christoph},
  title   = {Relatively Complete Verification of Probabilistic Programs: An Expressive Language for Expectation-Based Reasoning},
  journal = {Proceedings of the ACM on Programming Languages},
  volume  = {5},
  number  = {POPL},
  pages   = {39:1--39:30},
  year    = {2021},
  doi     = {10.1145/3434320}
}

@article{ZhangEtAl2024,
  author = {Zhang, Linpeng and Zilberstein, Noam and Kaminski, Benjamin Lucien and Silva, Alexandra},
  title = {Quantitative Weakest Hyper Pre: Unifying Correctness and Incorrectness Hyperproperties via Predicate Transformers},
  journal = {Proceedings of the ACM on Programming Languages},
  volume = {8}, number = {OOPSLA2}, articleno = {300},
  numpages = {51}, year = {2024}, doi = {10.1145/3689740}
}

@article{MaillardEtAl2020,
  author = {Maillard, Kenji and Hri{\c{t}}cu, C{\u{a}}t{\u{a}}lin and Rivas, Exequiel and Van Muylder, Antoine},
  title = {The Next 700 Relational Program Logics},
  journal = {Proceedings of the ACM on Programming Languages},
  volume = {4}, number = {POPL}, articleno = {4},
  numpages = {33}, year = {2020}, doi = {10.1145/3371072}
}

@phdthesis{Kaminski2019Calculi,
 author = {Kaminski, Benjamin Lucien},
 title = {Advanced Weakest Precondition Calculi for Probabilistic Programs},
 school = {RWTH Aachen University},
 address = {Aachen, Germany},
 year = {2019},
 doi = {10.18154/RWTH-2019-01829}
}

@misc{Marks2024Computability,
 author = {Marks, Andrew},
 title = {Computability Theory},
 year = {2024},
 howpublished = {Lecture notes, University of California, Berkeley},
 url = {https://math.berkeley.edu/~marks/notes/computability_notes_v1.pdf}
}

\end{document}